\DocumentMetadata{}
\documentclass[acmsmall]{acmart}

\usepackage[T1]{fontenc}
\usepackage[utf8]{inputenc}
\usepackage[english]{babel}
\usepackage{microtype}
\usepackage{pifont}

\usepackage{amsmath}
\usepackage{amssymb}
\usepackage{blkarray}
\usepackage{bbm,bm}
\usepackage{mathtools}

\AtBeginDocument{%
\setlength{\belowdisplayskip}{2pt}
\setlength{\belowdisplayshortskip}{2pt}
\setlength{\abovedisplayskip}{3pt}
\setlength{\abovedisplayshortskip}{3pt}
}

\usepackage{algorithm}
\usepackage{algorithmicx}
\usepackage{algpseudocode}

\usepackage{booktabs,multirow,array,ragged2e}
\usepackage{graphicx}
\usepackage{wrapfig}
\usepackage[caption=false,font=footnotesize,subrefformat=parens,labelformat=parens]{subfig}
\usepackage{capt-of}
\usepackage{xcolor}
\usepackage[most]{tcolorbox}

\newcommand{\openrangym}[0]{OpenRAN Gym\xspace}

\usepackage{siunitx}
\usepackage{xspace}
\xspaceaddexceptions{'}
\usepackage{enumitem}
\usepackage{balance}
\usepackage{soul}
\usepackage{subcaption}
\usepackage{orcidlink}

\newcommand{\acmcaption}[1]{%
\Description{#1}%
\caption{#1}%
}

\DeclareTextFontCommand{\mytexttt}{\ttfamily\hyphenchar\font=45\relax}

\newcommand{\eg}{\textit{e.g.},\xspace}
\newcommand{\ie}{\textit{i.e.},\xspace}

\newcommand{\simpletitle}[1]{\medskip\noindent\textbf{#1}.\xspace}

\newcommand{\ran}{\ac{ran}\xspace}
\newcommand{\drl}{\ac{drl}\xspace}
\newcommand{\nearrt}{Near-RT\xspace}
\newcommand{\nonrt}{Non-RT\xspace}

\newcommand{\argmin}[1]{\underset{#1}{\mathop{\textrm{argmin}~}}}

\newcommand\txbrate{\relax\ifmmode\mathtt{tx\_bit\-rate}\else\mytexttt{tx\_bit\-rate}\fi\xspace}
\newcommand\txpkts{\relax\ifmmode\mathtt{tx\_packets}\else\mytexttt{tx\_packets}\fi\xspace}
\newcommand\dlbuff{\relax\ifmmode\mathtt{DWL\_buffer\_size}\else\mytexttt{DWL\_buffer\_size}\fi\xspace}

\usepackage[printonlyused]{acronym}

\acrodef{ai}[AI]{Artificial Intelligence}
\acrodef{xai}[XAI]{EXplainable Artificial Intelligence}
\acrodef{ml}[ML]{Machine Learning}
\acrodef{dl}[DL]{Deep Learning}
\acrodef{aml}[AML]{Adversarial Machine Learning}
\acrodef{nn}[NN]{Neural Networks}
\acrodef{dnn}[DNN]{Deep Neural Networks}
\acrodef{lstm}[LSTM]{Long-Short Term Memory}
\acrodef{gnn}[GNN]{Graph Neural Networks}
\acrodef{gan}[GAN]{Generative Adversarial Networks}
\acrodef{mae}[MAE]{Mean Absolute Error}
\acrodef{mse}[MSE]{Mean Square Error}

\acrodef{shap}[SHAP]{SHapely Additive exPlanations}
\acrodef{lime}[LIME]{Local Interpretable Model-agnostic Explanations}
\acrodef{xgb}[XGBoost]{Extreme Gradient Boosting}
\acrodef{lrp}[LRP]{LayeR-wise backPropagation}
\acrodef{fgsm}[FGSM]{Fast Gradient Sign Method}
\acrodef{bim}[BIM]{Basic Iterative Method}
\acrodef{dt}[DT]{Decision Tree}
\acrodefplural{DT}[DTs]{Decision Trees}

\acrodef{xrl}[XRL]{EXplainable Reinforcement Learning}
\acrodef{rl}[RL]{Reinforcement Learning}
\acrodef{drl}[DRL]{Deep Reinforcement Learning}
\acrodef{crl}[CRL]{Casual Reinforcement Learning}
\acrodef{dqn}[DQN]{Deep Q-Network}
\acrodef{ppo}[PPO]{Proximal Policy Optimization}
\acrodef{a3c}[A3C]{Asynchronous Advantage Actor-Critic}
\acrodef{pl}[PL]{Propositional Logic}
\acrodef{gp}[GP]{General Purpose}
\acrodef{hl}[HL]{Hierarchical Learning}

\acrodef{ticc}[TICC]{Toeplitz Inverse Covariance-Based Clustering}
\acrodef{mrf}[MRF]{Markov Random Field}
\acrodef{bic}[BIC]{Bayesian Information Criterion}
\acrodef{gmrf}[GMRF]{Gaussian Markov Random Field}

\acrodef{tkeo}[TKEO]{Teager–Kaiser energy operator}
\acrodef{sem}[SEM]{Standard Error of the Mean}
\acrodef{hd}[HD]{Hellinger Distance}
\acrodef{aci}[ACI]{Adaptive Conformal Inference}
\acrodef{cov}[CoV]{Coefficient of Variation}
\acrodef{auroc}[AUROC]{Area Under the Receiver Operating Characteristic Curve}
\acrodef{mlp}[MLP]{Multilayer Perceptron}
\acrodef{mpc}[MPC]{Model Predictive Control}
\acrodef{dtw}[DTW]{Dynamic Time Warping}
\acrodef{adf}[ADF]{Augmented Dickey--Fuller}
\acrodef{kpss}[KPSS]{Kwiatkowski--Phillips--Schmidt--Shin}
\acrodef{kl}[KL]{Kullback--Leibler}
\acrodef{cl}[CL]{Continual Learning}
\acrodef{gae}[GAE]{Generalized Advantage Estimation}
\acrodef{ood}[OOD]{Out-of-Distribution}

\acrodef{ran}[RAN]{Radio Access Network}

\acrodef{mno}[MNO]{Mobile Network Operator}
\acrodef{bs}[BS]{Base Station}
\acrodefplural{BS}[BSs]{Base Stations}
\acrodef{gnb}[gNB]{next Generation Node B}
\acrodefplural{gNB}[gNBs]{next Generation Node Bs}
\acrodef{enb}[eNB]{evolved Node B}
\acrodefplural{eNB}[eNBs]{evolved Node Bs}
\acrodef{ue}[UE]{User Equipment}
\acrodef{ru}[RU]{Radio Unit}
\acrodef{du}[DU]{Distributed Unit}
\acrodef{cu}[CU]{Central Unit}

\acrodef{tbs}[TBS]{Tranport Block Size}
\acrodef{rrc}[RRC]{Radio Resource Control}
\acrodef{mcs}[MCS]{Modulation and Coding Scheme}
\acrodef{tti}[TTI]{Transmission Time Interval}
\acrodef{prb}[PRB]{Physical Resource Block}
\acrodefplural{PRB}[PRBs]{Physical Resource Blocks}
\acrodef{rnti}[RNTI]{Radio Network Temporary Identifier}
\acrodefplural{RNTI}[RNTIs]{Radio Network Temporary Identifiers}

\acrodef{embb}[eMBB]{enhanced Mobile BroadBand}
\acrodef{mmtc}[mMTC]{massive Machine-type Communications}
\acrodef{urllc}[URLLC]{Ultra-Reliable and Low Latency Communications}
\acrodef{mcs}[MCS]{Modulation and Coding Scheme}

\acrodef{qos}[QoS]{Quality of Service}
\acrodef{kpi}[KPI]{Key Performance Indicator}
\acrodefplural{kpi}[KPIs]{Key Performance Indicators}
\acrodef{kpm}[KPM]{Key Performance Measurement}
\acrodefplural{kpm}[KPMs]{Key Performance Measurements}
\acrodef{sla}[SLA]{Service Level Agreement}
\acrodef{isp}[ISP]{Internet Service Providers}
\acrodef{uav}[UAV]{Unmanned Aerial Vehicle}
\acrodef{mdp}[MDP]{Markov Decision Process}
\acrodef{abr}[ABR]{Adaptive Bit Rate}

\acrodef{ric}[RIC]{RAN Intelligent Controller}
\acrodef{smo}[SMO]{Service Management and Orchestrator}

\acrodef{srn}[SRN]{Standard Radio Node}
\acrodef{rmr}[RMR]{RIC Message Router}

\acrodef{ht}[HT]{High-Throughput}
\acrodef{ll}[LL]{Low-Latency}

\acrodef{dwl}[DWL]{downlink}

\acrodef{qoe}[QoE]{Quality of Experience}
\acrodef{ott}[OTT]{Over-the-Top}

\acrodef{osc}[OSC]{O-RAN Software Community}
\acrodef{mgen}[MGEN]{Multi-Generator}

\acrodef{rf}[RF]{Radio Frequency}
\acrodef{leo}[LEO]{Low Earth Orbit}
\acrodef{rtt}[RTT]{Round-Trip Time}
\acrodef{itu}[ITU]{International Telecommunication Union}
\acrodef{mr}[MR]{Measurement Report}
\acrodef{owd}[OWD]{One-Way Delay}
\acrodef{ipdv}[IPDV]{IP Delay Variation}

\usepackage{xurl}

\usepackage{dblfloatfix}

\newcommand{\framework}{\textsc{MaaT}\xspace}
\newcommand{\frameworkx}{\textsc{MaaT}\xspace}

\setcopyright{acmcopyright}
\copyrightyear{2027}
\acmYear{2027}
\acmDOI{XXXXXXX.XXXXXXX}

\acmConference[CoNEXT'27]{CoNEXT}{December 6--9, 2026}{Rio de Janeiro, Brazil}
\acmBooktitle{CoNEXT, December 6--9, 2026, Rio de Janeiro, Brazil}

\usepackage{tikzpagenodes,etoolbox}
\usepackage[contents={}]{background}
\AddEverypageHook{%
	\ifnumequal{\thepage}{1}{%
		\tikz[remember picture,overlay]{%
			\node[draw,
			minimum width=\textwidth,
			text width=0.99\textwidth,
			font=\footnotesize,
			] 
			at ([yshift=6pt]current page header area) 
			{%
				This is the author's accepted version of the article. The final version published by ACM is C. Fiandrino, A. Duttagupta, P. Fernández, I. Bravo, M. Jabbari, L. Bonati, S. D’Oro, M. Polese, Joerg Widmer, and T. Melodia ``\frameworkx: Conformal Regime Adaptation for Learning-Based Network Systems,'' ACM International Conference on emerging Networking EXperiments and Technologies (CoNEXT), Rio de Janeiro, Brazil, 2027, pp. TBD, doi: TBD..%
			};
		}%
	}{}
}

\begin{document}


\title[\frameworkx: Conformal Regime Adaptation for Learning-Based Network Systems]{\frameworkx: Conformal Regime Adaptation for Learning-Based Network Systems}

\author[C. Fiandrino]{Claudio Fiandrino\,\orcidlink{0000-0002-4323-4355}}
\email{claudio.fiandrino@imdea.org}
\orcid{0000-0002-4323-4355}
\affiliation{%
	\institution{IMDEA Networks Institute}
	\streetaddress{}
	\city{Madrid}
	\country{Spain}
}

\author[A. Duttagupta]{Abhishek Duttagupta\,\orcidlink{}}
\email{abhishek.duttagupta@imdea.org}
\orcid{}
\affiliation{%
	\institution{IMDEA Networks Institute}
	\streetaddress{}
	\city{Madrid}
	\country{Spain}
}

\author[P. Fernández Pérez]{Pablo Fernández Pérez\,\orcidlink{0009-0009-5299-1057}}
\email{pablo.fernandez@imdea.org}
\orcid{0009-0009-5299-1057}
\affiliation{%
	\institution{IMDEA Networks Institute}
	\streetaddress{}
	\city{Madrid}
	\country{Spain}
}

\author[I. Bravo]{Iñaki Bravo\,\orcidlink{0009-0008-2449-5884}}
\email{inaki.bravo@imdea.org}
\orcid{0009-0008-2449-5884}
\affiliation{%
	\institution{IMDEA Networks Institute}
	\streetaddress{}
	\city{Madrid}
	\country{Spain}
}

\author[M. Jabbari]{MohammadErfan Jabbari\,\orcidlink{}}
\email{mohammaderfan.jabbari@imdea.org}
\orcid{}
\affiliation{%
	\institution{IMDEA Networks Institute}
	\streetaddress{}
	\city{Madrid}
	\country{Spain}
}

\author[L. Bonati]{Leonardo Bonati\,\orcidlink{0000-0002-1511-1833}}
\email{l.bonati@northeastern.edu}
\orcid{0000-0002-1511-1833}
\affiliation{%
	\institution{Institute for Intelligent Networked Systems, Northeastern University}
	\streetaddress{}
	\city{Boston}
	\country{USA}
}

\author[S. D'Oro]{Salvatore D'Oro\,\orcidlink{0000-0002-7690-0449}}
\email{s.doro@northeastern.edu}
\orcid{0000-0002-7690-0449}
\affiliation{%
	\institution{Institute for Intelligent Networked Systems, Northeastern University}
	\streetaddress{}
	\city{Boston}
	\country{USA}
}

\author[M. Polese]{Michele Polese\,\orcidlink{0000-0002-9740-134X}}
\email{m.polese@northeastern.edu}
\orcid{0000-0002-9740-134X}
\affiliation{%
	\institution{Institute for Intelligent Networked Systems, Northeastern University}
	\streetaddress{}
	\city{Boston}
	\country{USA}
}

\author[J. Widmer]{Joerg Widmer\,\orcidlink{0000-0001-6667-8779}}
\email{joerg.widmer@imdea.org}
\orcid{0000-0001-6667-8779}
\affiliation{%
	\institution{IMDEA Networks Institute}
	\streetaddress{}
	\city{Madrid}
	\country{Spain}
}

\author[T. Melodia]{Tommaso Melodia\,\orcidlink{0000-0002-2719-1789}}
\email{melodia@northeastern.edu}
\orcid{0000-0002-2719-1789}
\affiliation{%
	\institution{Institute for Intelligent Networked Systems, Northeastern University}
	\streetaddress{}
	\city{Boston}
	\country{USA}
}

\begin{abstract}
\ac{drl} promises adaptive network control, yet learned policies generalize poorly when network conditions shift: a single policy underperforms across distinct conditions, while continual learning suffers from forgetting. Online fine-tuning, drift detectors, and mixtures of experts react only after performance has dropped and rely on hand-crafted thresholds.

Fortunately, we find that network behavior does not drift arbitrarily, but clusters into a small number of recurring \emph{regimes}, spans of operation during which the relevant dynamics are statistically stable. Our key insight is that these regimes can be learned once and recognized afterwards, rather than chased by continual learning. \framework exploits this insight. \textit{Offline}, it discovers regimes via temporal clustering, trains a specialized \ac{drl} agent for each, derives a \ac{pl} description of it, and calibrates a \emph{conformal acceptance region}. \textit{Online}, \framework uses these regions to identify the active regime and hands control to its specialist. The conformal acceptance region makes \framework trustworthy: calibrated from held-out data, it admits a regime's samples at an error rate~$\alpha$ under exchangeability between calibration and deployment. When the classification is ambiguous, \framework hands control to the nearest regime's specialist. If no known regime matches, these conditions are flagged as a candidate new regime for offline specialization.

We evaluate \framework on four datasets for regime discovery and on two end-to-end \ac{drl} control loops: \ac{abr} streaming on two 5G datasets, and \ac{ran} slicing and scheduling on Colosseum. Our results show that specialization is effective when the regime is not observable from the policy's own input, as is common in network control. On \ac{ran}, where distinct and demanding regimes recur, \framework's specialists achieve up to $2.7\times$ the median throughput of continual learning and a higher median throughput than a general-purpose agent (by $2$ to $17\%$), with more stable allocations. On \ac{abr}, the specialists are within $2\%$ of a well-trained single policy when the policy observes the past throughput, and improve \ac{qoe} by $5.9\%$ when this information is directly observable. Finally, \framework identifies the active regime in under $0.5$~ms, which makes it suitable for time-constrained control loops.
\end{abstract}

\ccsdesc[500]{Computing methodologies~Reinforcement learning}
\ccsdesc[500]{Networks~Mobile networks}
\ccsdesc[300]{Networks~Network resources allocation}


\settopmatter{printfolios=true}

\maketitle
\renewcommand{\shortauthors}{C. Fiandrino et al.}

\acresetall

\section{Introduction}
\label{sec:intro}

The adaptive optimization capabilities of \ac{drl} have made it a key solution for next-generation network automation and control.  \ac{drl} has proven effective across the protocol stack, from \ac{abr} streaming~\cite{mao2017pensieve,yan2020puffer,patel2024gelato} and congestion control~\cite{jay2019deep,yen2023sage} to mobile resource allocation~\cite{xu-drl-infocom18,li2023tapfinger}, handover~\cite{ho2022joint}, scheduling and slicing~\cite{tmc-coloran-wines}, and joint control of computing and radio resources~\cite{vrain-andres-mobicom19,cloudric-mobicom}.

\ac{drl} agents trained in simulation/emulation learn a general policy~\cite{tmlcn-mmimo-paper,tmc-coloran-wines}, but face a ``sim-to-real'' gap that forces online retraining~\cite{yan2020puffer}, degrading performance during exploration~\cite{drl-policy-learning} and risking ``catastrophic forgetting''~\cite{hamadanian2022reinforcement}. Mitigations span meta-learning~\cite{finn2017meta-rl}, continual learning~\cite{kirk2017ecw}, contextual \ac{rl}~\cite{predicting-context-rl,hamadanian2023online}, safe fallbacks~\cite{hamadanian2022demystifying}, and hierarchical policies~\cite{hrl-survey,qiao22a-icml}. All are \emph{reactive}: they act only after performance drops and rely on hand-crafted thresholds.

These approaches share a limitation: \textit{they treat non-stationarity as continuous drift in a single process.} Our key insight is that network behavior does not drift arbitrarily but clusters into a few recurring \emph{regimes}, spans of operation with statistically stable dynamics (\S\ref{subsec:clust-exists}).\footnote{In the rest of the paper we use the terms regime, cluster, and context interchangeably.} In \ac{leo} satellite networks, terminals cycle through line-of-sight, obstructed, and handoff conditions; \ac{abr} sessions shift between bandwidth- and buffer-constrained regimes~\cite{yan2020puffer}. A single ``average'' policy for conflicting regimes can suffer gradient interference: updates that help one regime hurt another, which slows convergence and increases variance~\cite{yu-pcgrad-neurips20} (\S\ref{subsec:gp-fails}). The lack of regime awareness also creates an interpretability gap: operators cannot tell whether an action reflects appropriate learned behavior or a spurious generalization from a conflicting regime.

We introduce \frameworkx, a framework for \emph{regime-oriented learning} that builds on our key insight in two phases (\S\ref{sec:maat-design}). \emph{Offline}, \frameworkx uses \ac{ticc}~\cite{ticc-kdd} to discover regimes, trains one specialized \ac{drl} agent per regime, models each with a \ac{gmrf} from which it derives a human-readable \ac{pl} description, and calibrates a \emph{conformal acceptance region} $R_c(\alpha)$ at a configurable error rate~$\alpha$. \emph{Online}, a single $\alpha$ governs every classification outcome and replaces the ad-hoc, per-deployment thresholds that prior systems apply at this decision: in under $0.5$~ms, \frameworkx hands a window inside one region to that regime's specialist, routes an ambiguous one to the nearest specialist, and flags one matching no region as a candidate new regime (absent in prior switching approaches~\cite{aio-icra}), which triggers training a new specialist offline. The region carries a finite-sample $1-\alpha$ guarantee under exchangeability alone, with no distributional assumption, and an online update keeps the long-run error at~$\alpha$ when drift breaks exchangeability. Unlike contextual-\ac{rl}~\cite{hamadanian2023online,ge-chroma-mobicom23,predicting-context-rl} and expert-selection~\cite{yang2020efficient} schemes, \frameworkx adds no separately trained selector: it reuses the per-regime generative models as the runtime conformity score, and the \ac{pl} descriptions only explain \emph{why} a regime was selected without gating any decision.

Specialization by network condition is not new to networking. For instance, CS2P fits one throughput predictor per cluster of video sessions~\cite{sun2016cs2p}, and Oboe switches \ac{abr} configurations according to the throughput condition~\cite{akhtar2018oboe}. Unlike these systems, \frameworkx \textit{(i)} learns regimes from multivariate telemetry rather than from a grid of throughput statistics; \textit{(ii)} keeps one trained policy per regime; and \textit{(iii)} can answer that no known regime matches (\S\ref{sec:rel-works}).

We evaluate \frameworkx on four datasets for regime discovery and on two end-to-end control loops (\S\ref{sec:experiments}): \ac{abr} streaming~\cite{mao2017pensieve} on two real 5G datasets~\cite{narayanan2020lumos5g,raca2020beyond}, and \ac{ran} slicing and scheduling~\cite{tmc-coloran-wines} on Colosseum~\cite{colosseum}. Our key finding is that specialization is effective when the regime is not observable from the policy's own input, which is common in network control, where controllers act on short, local telemetry (\eg per-slice \acp{kpi} in an xApp). On \ac{ran}, the specialists achieve up to $2.7\times$ the median throughput of continual learning on the demanding regimes and achieve a higher median throughput than a general-purpose agent retrained with the same per-agent budget. On \ac{abr}, when the policy observes the past throughput, from which it can tell the regimes apart, the specialists are within $2\%$ of a well-trained single policy; when it does not, they improve \ac{qoe} by $5.9\%$ ($10.4\%$ when the true regime is known). Moreover, with the same experts, \frameworkx's selection matches or exceeds that of Oboe and switches $2.3$--$5.6\times$ less often.

\simpletitle{Ethics and Use of Generative AI} This work does not raise any ethical concerns. We acknowledge the use of generative AI tools in generating software code and data visualization scripts.

\section{Background}
\label{sec:bck}

\subsection{Background on DRL}
\label{subsec:bck-drl}

In \ac{rl} (and its deep variant, \ac{drl}), an agent interacts with an \textit{environment} modeled as a \ac{mdp}~\cite{sutton2018reinforcement}. At each time step $t$, the agent observes a \textit{state} $s_t \in \mathcal{S}$, selects an \textit{action} $a_t \in \mathcal{A}$ using a \textit{policy} $\pi(a \mid s)$, receives a \textit{reward} $r(s_t,a_t)$, and the environment transitions to $s_{t+1} \sim P(\cdot \mid s_t,a_t)$. The agent learns a policy that maximizes the expected discounted return $\mathbb{E}\big[\sum_{t\ge 0}\gamma^t r(s_t,a_t)\big]$, with discount factor $\gamma \in (0,1)$.

In networking, $s_t$ is typically a vector of observed \acp{kpi} (\eg throughput, buffer occupancy, signal strength), hence $\{s_t\}$ forms a multivariate time series.

\subsection{Background on Time Series Clustering}
\label{subsec:bck-clust}

Regimes can be identified by time-series clustering: each length-$w$ window $X_t=[x_t,\ldots,x_{t+w-1}]$ of an $n$-variate series is assigned to one of $|\mathcal{C}|$ regimes by its dynamics. Distance-based methods over raw windows (Euclidean or \ac{dtw}), motifs~\cite{motifs-discovery}, or semantic/causal abstractions~\cite{tagm-kdd} often miss (i) cross-\ac{kpi} dependencies and (ii) temporal persistence of regimes.

\ac{ticc}~\cite{ticc-kdd} addresses both, jointly learning the regimes and their assignments under a temporal-consistency penalty. It models each regime $c$ as a \emph{Gaussian Markov random field} (\ac{gmrf}): a Gaussian over the stacked window $X_t\in\mathbb{R}^{nw}$ whose precision matrix $\Theta_c\in\mathbb{R}^{nw\times nw}$ records which \acp{kpi} and lags are conditionally dependent. A zero entry $\Theta_{ij}\!=\!0$ marks conditional independence, so the sparsity pattern of $\Theta_c$ is an interpretable dependency graph, a compact fingerprint of the regime. \ac{ticc} keeps $\Theta_c$ block-Toeplitz to share parameters across lags, and the regime count $|\mathcal{C}|$ is chosen by \ac{bic}~\cite{bic}.\footnote{\ac{ticc}'s \ac{bic} counts overlapping windows as independent observations and therefore overstates the evidence for more regimes. We use it as a relative score and cross-check $|\mathcal{C}|$ with held-out coverage (\S\ref{subsec:clust-exists}). On the Irish 5G traces (\S\ref{subsubsubsec:impl-abr}) we replace the window count with an effective sample size that accounts for the overlap and confirm $|\mathcal{C}|$ by held-out log-likelihood.} The learning problem is:
\begin{align}
	\argmin{\mathbf{\Theta} \in \mathcal{T}, \mathbf{P}}  \!\! \sum_{c\in\mathcal{C}} \Bigg[ \overbrace{\|\lambda \circ \Theta_c\|_1}^{\text{\normalfont sparsity}} + \!\!\!
	\sum_{X_t \in P_c} \left( \overbrace{-\ell\ell(X_t,\Theta_c)}^{\text{\normalfont log-likelihood}} + \overbrace{\beta \mathbbm{1}\{X_{t-1} \not\in P_c\}}^{\text{\normalfont temporal consistency}} \right)\Bigg],
	\label{overallProb}
\end{align}
where $\mathbf{P}$ assigns windows to regimes, $P_c$ is regime $c$'s window set, $\|\lambda \circ \Theta_c\|_1$ promotes sparsity, and $\beta \mathbbm{1}\{X_{t-1} \not\in P_c\}$ penalizes frequent switches. The following equation measures how well a window fits a regime:
\begin{equation}
	\ell\ell(X_t,\Theta_c) = -\tfrac{1}{2} (X_t - \mu_c)^{\!\top} \Theta_c (X_t - \mu_c) + \tfrac{1}{2} \log\det \Theta_c - \tfrac{nw}{2}\log(2\pi),
	\label{loglikelihood}
\end{equation}
with $\mu_c$ the regime mean; a higher $\ell\ell$ means $X_t$ fits regime $c$ better. \ac{ticc} natively assigns a window by maximizing this score under the switching penalty; \frameworkx instead reuses $\ell\ell$ as the \emph{conformity score} of a calibrated acceptance region (\S\ref{sec:maat-design}), which is what yields its single-$\alpha$ guarantee.

\section{Motivation}
\label{sec:motiv}

\subsection{Network Dynamics are Few and Recurrent}
\label{subsec:clust-exists}
We model a \emph{regime} as a maximal stationarity segment of the multivariate \ac{kpi} series that recurs, fingerprinted by the precision matrix $\Theta_c$ of a \ac{gmrf}. Under this definition, we show that regimes \textit{exist}, are (\textit{i})~\emph{few}, (\textit{ii})~\emph{recurrent}, and (\textit{iii})~the within-segment process is \emph{not a drifting random walk}. We compute \ac{ticc} on four use cases representing distinct downstream \ac{drl} control problems: 
\begin{enumerate}[label=$\bullet$ \textit{D\arabic*:},
	ref=\textit{Dataset\,\arabic*},
	wide=0\parindent,
	listparindent=0pt,
	align=left]
	\item \label{d1} LEO satellite network measurement dataset~\cite{zhao2024lens} with \acp{kpi} like \ac{rtt} statistics in uplink/downlink delay, jitter, packet loss, and throughput;
	\item \label{d2} \ac{abr} streaming datasets~\cite{narayanan2020lumos5g} with buffer levels, the last chosen bitrate, download delay and throughput, and the number of chunks remaining;
	\item \label{d3} ``Madrid-dataset''~\cite{pablo-dataset} contains ms-level information of data volume and radio resource allocations per active user (totaling over $350$~hours of traffic across three 4G \acp{bs});
	\item \label{d4} ``Zindi'' \textit{Spatio-Temporal Beam-Level Traffic Forecasting} dataset (from the \ac{itu} AI/ML challenge hosted on Zindi) with beam-level \acp{kpi} measurements from $2880$ beams across $30$ \acp{bs} (five weeks of real traffic at $1$-hour granularity).
\end{enumerate}

\begin{figure}[t]
	\begin{minipage}[t]{0.44\columnwidth}
		\centering
		\includegraphics[width=\linewidth, keepaspectratio]{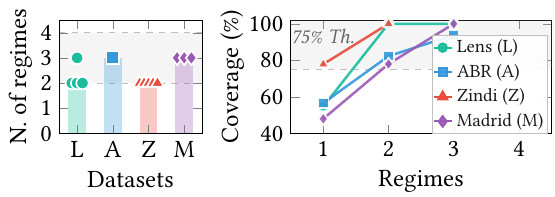}%
		\vspace*{-2ex}%
		\acmcaption{Regimes are few (left); the top 2 regimes capture 77--100\% of the behavior (right).}%
		\label{fig:regimes-struct}%
	\end{minipage}\hfill
	\begin{minipage}[t]{0.54\columnwidth}
		\centering
		\includegraphics[width=\linewidth, keepaspectratio]{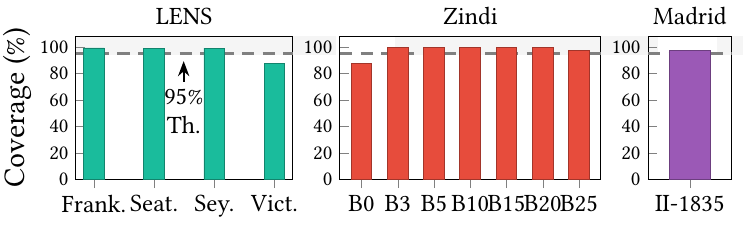}%
		\vspace*{-2ex}%
		\acmcaption{Regime coverage exceeds a 95\% threshold (dashed) in all cases but two.}%
		\label{fig:regimes-unseen-data}%
	\end{minipage}%
	\vspace*{-3ex}%
\end{figure} 

\begin{figure}
	\centering
	\includegraphics[width=.6\columnwidth, keepaspectratio]{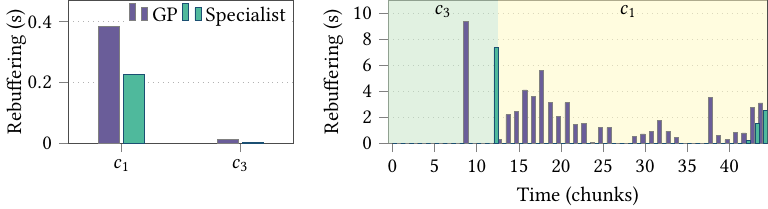}%
	\vspace*{-3ex}%
	\acmcaption{General policies face issues when regime dynamics are very different, while specialists do better}%
	\label{fig:mot-gp-ra}%
	\vspace*{-3ex}%
\end{figure}

\simpletitle{Regimes are few} Across all cases, \ac{bic} selects $|\mathcal{C}|\!\in\!\{1,2,3\}$. For \ref{d1} (LENS) the per-city selection is $|\mathcal{C}|\!=\!2$ for three cities and $|\mathcal{C}|\!=\!3$ for one; for \ref{d3} (Madrid) all three cells choose $|\mathcal{C}|\!=\!3$; for \ref{d2} (\ac{abr}), \ac{ticc} returns $5$ raw clusters of which two are negligible ($4.6\%$ and $1.6\%$ of windows) and discarded, leaving $|\mathcal{C}|\!=\!3$ effective regimes. For \ref{d4} (Zindi), \ac{bic} selects $|\mathcal{C}|\!=\!2$ on $11$ of $30$ \acp{bs} and $|\mathcal{C}|\!=\!1$ on the remaining $19$. The top two regimes capture $77\%$--$100\%$ of the observed behavior in every unit with $|\mathcal{C}|\!\geq\!2$ (Figure~\ref{fig:regimes-struct}).

\simpletitle{Regimes are recurrent} When $|\mathcal{C}|>1$, the regimes are revisited multiple times: \ref{d2} exhibits $172$ regime segments in its training trace; \ref{d3} cells $75$--$94$; \ref{d1} cities $8$--$19$; and \ref{d4} \acp{bs} show $2$--$7$ each (five weeks of real traffic at 1-hour granularity, as \ref{d4} regimes last days). The empirical transition matrices are off-diagonal: systems return to visited regimes rather than progressing in a one-shot sequence.

\simpletitle{Stationary within segments} Across $1{,}207$ (segment, feature) pairs in all datasets, the \ac{adf} test rejects the unit-root null in $\mathbf{83.7\%}$ of cases and the \ac{kpss} test does not reject stationarity in $74.5\%$ (joint $66.1\%$). This ADF rate refutes the drift hypothesis: within-regime, dynamics are not drifting random walks. The residual KPSS failures reflect bounded slow drift \emph{within} a regime, which the calibration of \S\ref{sec:maat-design} is built to absorb.

\simpletitle{When a single regime suffices} On the $19$ \ref{d4} \acp{bs} where \ac{bic} selects $|\mathcal{C}|\!=\!1$, forcing two clusters leaves one with $\geq\!97\%$ of the windows. Where multiple regimes do exist, they generalize: training \ac{ticc} on the first $70\%$ of each trace and classifying the held-out $30\%$ yields $>\!87\%$ coverage (Figure~\ref{fig:regimes-unseen-data}), confirming regime structure is a property of the process, not a fit-set artifact.

\subsection{Single-Model Views Fail}
\label{subsec:gp-fails}

One alternative to per-regime specialists are single-models: \textit{(i)} one model with smoothly time-varying parameters, or \textit{(ii)} one \emph{policy} general-purpose continually adapted. Both compress conflicting regimes into a single parameter vector, and both fail as detailed next. The single vector is also costly to maintain: a continually adapted policy re-explores on every recurrence and risks overwriting other regimes (forgetting), so it incurs the adaptation cost at every recurrence rather than once per regime.

\simpletitle{One generative model underfits} On \ref{d1}--\ref{d4} (\S\ref{subsec:clust-exists}) we score \ac{ticc}'s piecewise model against a parameter-matched continuous-drift baseline (smoothly time-varying Gaussians) on the held-out late $50\%$; the two differ only in how they group windows by data similarity vs.\ time. \ac{ticc} wins on held-out log-likelihood in $78\%$ of cases, failing only on the \emph{single-regime} cases of \ref{d4}.

\simpletitle{One policy underperforms specialists} The same limitation appears in the policy space (Figure~\ref{fig:mot-gp-ra}). To isolate the value of regime structure from any selection mechanism, we route a per-regime \ac{drl} specialist by \ac{ticc}'s label alone, with \emph{none} of \frameworkx's online components, against a single \ac{gp} policy on held-out \ac{abr} traces of \ref{d2}. Even this minimal routing cuts rebuffering by $1.7\times$ in~$c_1$ and $5\times$~$c_3$ (left). The cause is gradient dominance: $c_3$ holds most of the probability mass and the largest \ac{qoe}, so the shared optimum is pulled toward an aggressive bitrate that exceeds capacity in lower-rate regimes yielding rebuffering. Per-regime specialists learn to tailor bitrate requests (right). These gains are a lower bound: a hard per-window label offers no calibrated handling of windows that fall \emph{between} regimes, and cannot flag a window matching \emph{no} regime. \frameworkx resolves both with calibrated ambiguity and novelty detection.

\begin{figure*}
	\centering%
	\includegraphics[width=0.85\textwidth,keepaspectratio]{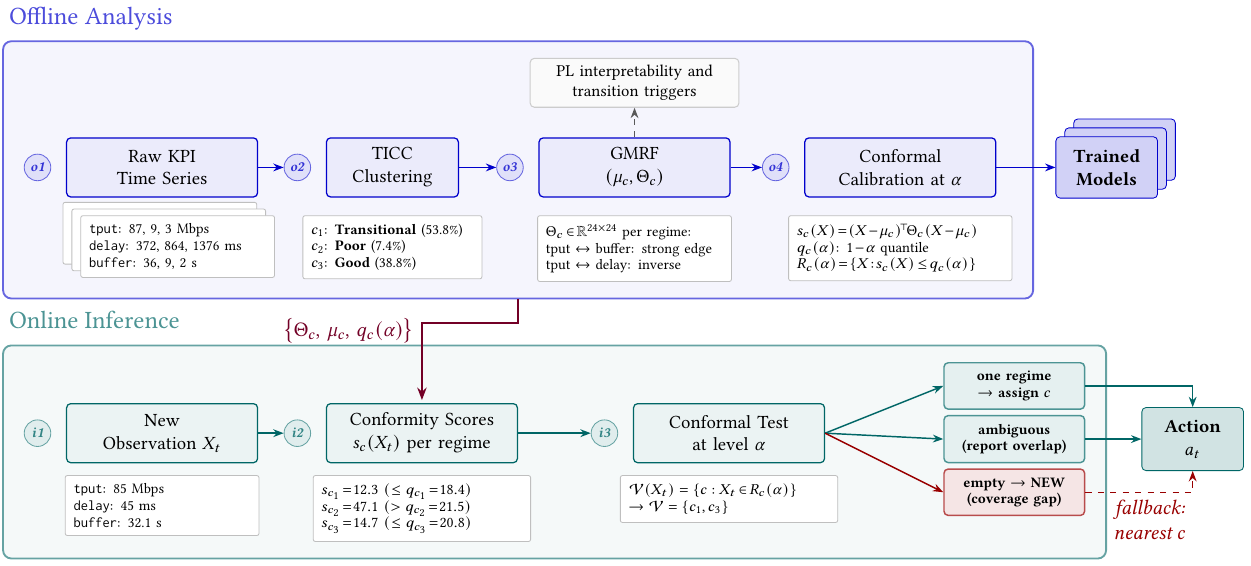}%
	\vspace*{-2ex}%
	\acmcaption{\frameworkx system architecture with a focus on offline and online pipelines}%
	\label{fig:maat-arch}%
	\vspace*{-2ex}%
\end{figure*}

\section{\textsc{MaaT} Design}
\label{sec:maat-design}
\frameworkx\footnote{We will make our artifacts publicly available if the paper is accepted.} handles regime classification, ambiguity, and novelty detection with a single conformal level~$\alpha$, the operator's tolerated error rate, through the two-stage pipeline of Figure~\ref{fig:maat-arch}.

\simpletitle{\frameworkx in a nutshell} In the \textit{offline} phase (Figure~\ref{fig:maat-arch}, top; \S\ref{subsec:offline-phase}), \frameworkx segments the raw \ac{kpi} series~(\textit{o1}) with \ac{ticc}~(\textit{o2}) and models each regime by a \ac{gmrf} of mean $\mu_c$ and precision $\Theta_c$~(\textit{o3}). A \emph{conformal calibration} step~(\textit{o4}) turns this geometry into a per-regime acceptance region $R_c(\alpha)$ at a chosen level~$\alpha$, covering $1-\alpha$ of the regime's calibration observations under exchangeability alone, with no assumption on data distribution. The same $\Theta_c$ yields interpretability in two ways: a \ac{pl} description of each regime from its propositional predicates (\S\ref{subsubsec:regime-disc}) and a catalogue of transition triggers, the feature-level changes that precede a regime change (\S\ref{subsubsec:transition}); together they explain \emph{why} a regime was selected or a change occurred.

In the \textit{online} phase (Figure~\ref{fig:maat-arch}, bottom; \S\ref{subsec:online-phase}), each new observation $X_t$~(\textit{i1}) is scored against every regime~(\textit{i2}) and tested for region membership at the same~$\alpha$~(\textit{i3}). A window inside exactly one $R_c(\alpha)$ is assigned to that regime, a window inside several is reported as ambiguous, and a window inside none is flagged as a candidate new regime; the same $\alpha$ governs all three outcomes.

\simpletitle{The design rationale} A learned router, such as a mixture-of-experts, a contextual-\ac{rl} agent, a hierarchical controller, or a gating classifier~\cite{hamadanian2023online,ge-chroma-mobicom23,predicting-context-rl,yang2020efficient}, could also pick the active regime. \frameworkx differs as follows. First, a router picks a known expert even for a new condition, unless a rejection threshold is added and tuned separately. Instead, \frameworkx marks a window that falls outside every region as a possible new regime, and creates a new regime with its own specialist once $N_{\min}$ such windows recur (\S\ref{subsubsec:new-regime}). Second, routers do not have built-in explanations, whereas \frameworkx explains each assignment with the predicates of the selected regime. Third, a router adds its own parameters and calibration, whereas \frameworkx reuses the offline \ac{gmrf} as its runtime score. We compare against learned routers, with and without a rejection option, in \S\ref{subsubsubsec:res-abr}.

\subsection{Offline Phase}
\label{subsec:offline-phase}

\subsubsection{Regime Discovery}
\label{subsubsec:regime-disc}
For each regime~$c$, \ac{ticc}~\cite{ticc-kdd} returns a sparse \ac{gmrf} precision matrix $\Theta_c$ encoding the conditional dependencies of the windowed feature vector. With $d$ features over a $w$-step window, $\Theta_c$ has dimension $(d\!\cdot\!w)\times(d\!\cdot\!w)$: for three features (throughput, delay, buffer) and $w\!=\!8$, it is a $24\times24$ matrix of $3\times3$ blocks $A_{i,j}$, one per pair of features.
Each sub-matrix $A_{i,j} \in \mathbb{R}^{w \times w}$ encodes dependencies between features $i$ and $j$ across all $w$~lag combinations. Diagonal blocks $\mathbf{A}_{i,i}$ capture \emph{autocorrelation}, \ie how a feature depends on its own past, while off-diagonal blocks $A_{i,j}$ ($i \neq j$) capture \emph{cross-feature temporal dependencies}.  For instance, $A_{\text{tput},\text{buf}}[3,0]$ encodes the conditional dependence between throughput at lag~3 and buffer at lag~0.

$\Theta_c$ is a sparse matrix, \ie  most entries are zero or near-zero, meaning that only a few variable pairs are conditionally dependent given all others. Sparsity is a desired property since it indicates that \ac{ticc} has identified the \emph{relevant} dependencies within each regime.

\subsubsection{Predicate Extraction from GMRF}
\label{subsubsec:fol-gmrf}

The \ac{gmrf} sparsity pattern of $\Theta_c$ admits a human-readable description of \emph{what makes each regime structurally distinct}. $\Theta_c$ is the adjacency matrix of an undirected graph~\cite{rue2005gaussian} where:
\begin{itemize}[
	wide=0\parindent,
	listparindent=0pt,
	=left]
	\item \textit{Nodes} represent feature-lag pairs (e.g., throughput at lag~0, delay at lag~3).
	\item \textit{Edges} exist between two nodes only if the corresponding variables are conditionally dependent given all others: \mbox{$\Theta_c[i,j] \neq 0 \Leftrightarrow$} edge $(i,j)$ exists.
	\item \textit{Edge weights} $|\Theta_c[i,j]|$ quantify the strength of each conditional dependency.
\end{itemize}
This graphical interpretation enables the extraction of \emph{atomic propositional predicates} that describe \emph{what makes each regime structurally distinct}. Each predicate is a Boolean test on $\Theta_c$ that evaluates to true or false on a given observation window. We derive four predicate types from the precision matrix of each cluster~$c$:
\begin{enumerate}[wide=0\parindent,
	listparindent=0pt,
	align=left]
	\item $\textit{StrongEdge}(v_i, v_j, c, \ell)$: the conditional dependency $|\Theta_c[i,j]|$ between $v_i$ and $v_j$ at lag offset~$\ell$ exceeds the $75$-th percentile of all edge weights;
	\item $\textit{WeakEdge}(v_i, v_j, c, \ell)$: the same conditional dependency $|\Theta_c[i,j]|$ falls below the $25$-th percentile, \ie $v_i$ and $v_j$ are near conditionally independent at lag~$\ell$;
	\item $\textit{HighVariance}(v_i, c)$: the diagonal precision $\Theta_c[i,i]$ is below the $25$-th percentile (perc.), \ie the feature has high conditional variance ($1/\Theta_c[i,i]$ is large);
	\item $\textit{LowVariance}(v_i, c)$: $\Theta_c[i,i]$ exceeds the $75$-th perc., \ie the feature has low conditional variance.
\end{enumerate}

The full predicate set grows combinatorially ($120$ edge predicates per cluster for $4$ features and $10$ lags), and adjacent lags are near-redundant. We refine it in three steps: (1)~we aggregate lags into \emph{instant} ($\ell\!=\!0$), \emph{recent} ($1\!\leq\!\ell\!\leq\!3$), and \emph{historical} ($\ell\!\geq\!4$) bins, keeping the maximum edge weight in each ($\geq\!70\%$ fewer predicates for $w\!=\!10$); (2)~we discard predicates whose mutual information with the cluster label is below $0.05$, as they do not distinguish regimes; (3)~we tag each feature value \textsc{low}/\textsc{med}/\textsc{high} by global P33/P66 thresholds from a T-Digest sketch~\cite{dunning2019tdigest} and record, for each cluster, how often each combination of levels occurs. This gives each regime a compact description like ``throughput \textsc{high}, delay \textsc{low}'' (Table~\ref{tab:maat-full-results}). Structural predicates alone cannot provide such a description: two regimes can share the same structure while operating at different levels. For example, throughput can increase and decrease according to the number of allocated \acp{prb} in two distinct regimes, and only the levels can show that throughput is high in one and low in the other.

\subsubsection{Transition Analysis}
\label{subsubsec:transition}

We also catalogue how regimes succeed one another in training: for each transition $c_i\!\to\!c_j$, we record the symbolic level change that triggers it (\eg throughput H$\to$M, delay L$\to$H) rather than raw values. Typically $3$--$5$ such \emph{trigger} signatures cover all observed transitions per use case. This catalogue is not consumed by the online procedure (\S\ref{subsec:online-phase}); it is an interpretability artifact that answers \emph{why} a regime change occurred.

\subsubsection{Conformal Calibration}
\label{subsubsec:conformal-calibration}

The interpretability layer of \S\ref{subsubsec:fol-gmrf} and \S\ref{subsubsec:transition} describes what each regime \emph{looks like}. We now turn it into a decision rule with a finite-sample probabilistic guarantee.

\simpletitle{Intuition} We ask whether $X_t$ lies among the typical $1\!-\!\alpha$ of a regime's observations: $R_c(\alpha)$ is the set that does. If $X_t$ falls in exactly one region we assign it there; in several, we report ambiguity with a calibrated overlap rate (\eg ``$95\%$ confidence the regime is $c_1$ or $c_3$''); in none, it lies in a coverage gap the same $\alpha$ delimits, flagging a candidate new regime.

\simpletitle{Conformity score} To measure how far a window sits from the regime's typical behavior, we use the squared Mahalanobis distance:
\begin{equation}
	\label{eq:conformity-score}
	s_c(X_t) \;=\; (X_t - \mu_c)^\top\,\Theta_c\,(X_t - \mu_c).
\end{equation}
This is the negative \ac{gmrf} log-likelihood of Eq.~\eqref{loglikelihood} (up to an affine transform), reused as a \emph{conformity} score: small means typical of~$c$, large means anomalous. Reusing $\Theta_c$ keeps the acceptance region an ellipsoid in \ac{ticc}'s Mahalanobis geometry, the same geometry that defines the regimes.

\simpletitle{Split-conformal calibration} For each regime~$c$ we hold out a calibration set $\mathcal{D}_c$ of windows assigned to~$c$ but not used to fit $\Theta_c$, and set the threshold $q_c(\alpha)$ to the $\lceil(1\!-\!\alpha)(n_c\!+\!1)\rceil$-th smallest conformity score ($n_c\!=\!|\mathcal{D}_c|$). The acceptance region is then
\begin{equation}
	\label{eq:acceptance-region}
	R_c(\alpha) \;=\; \bigl\{\, X : s_c(X) \le q_c(\alpha) \,\bigr\}.
\end{equation}
Under exchangeability between calibration and deployment observations of regime~$c$, the conformal coverage theorem~\cite{vovk2005alg,lei2018distfree} gives
\begin{equation}
	\label{eq:conformal-guarantee}
	\Pr[\,X \in R_c(\alpha)\,\bigm|\,X \text{ from } c\,] \;\ge\; 1-\alpha,
\end{equation}
\emph{finite-sample} and \emph{distribution-free}: the \ac{gmrf} serves only as a ranking score, so a misspecified one widens the region while $1-\alpha$ coverage holds whenever calibration and deployment scores are exchangeable. Overlapping windows make exchangeability only approximate, so we evaluate coverage empirically and correct drift with \ac{aci} (Eq.~\eqref{eq:aci}, \S\ref{subsec:regime-interpretation}).

\simpletitle{Scope of the guarantee} Eq.~\eqref{eq:conformal-guarantee} bounds the coverage of each region and, thus, the false-novelty rate. However, it does not bound the accuracy of the final assignment when several regions accept a window nor the power to detect a new regime. We measure both quantities empirically (\S\ref{subsec:online-selection}, \S\ref{subsubsubsec:res-abr}). For example, with $\alpha=5\%$, the region of each known regime accepts at least $95\%$ of its windows. 

\simpletitle{Per-regime (Mondrian) calibration} Different regimes induce different score distributions, so a pooled threshold gives uneven coverage; we calibrate $q_c(\alpha)$ per regime so the guarantee~\eqref{eq:conformal-guarantee} holds \emph{within} each regime, not just on average (Mondrian conformal~\cite{vovk2003mondrian}).

\simpletitle{Coverage gap} We define the \emph{coverage gap} as the set of windows that fall outside \emph{every} regime's acceptance region,
\begin{equation}
	\label{eq:coverage}
	\mathcal{G}(\alpha) \;=\; \bigl\{\, X \;:\; X \notin R_c(\alpha) \text{ for any } c\in\mathcal{C} \,\bigr\}.
\end{equation}
We call a window in $\mathcal{G}(\alpha)$ a \emph{gap window}: it either belongs to an unseen regime or is an atypical window of a known one, which happens at most with probability $\alpha$ as per Eq.~\eqref{eq:conformal-guarantee}. $\mathcal{G}(\alpha)$ is expected to be not empty: it is the formally delimited space where no known regimes fit and it is used online for novelty trigger (\S\ref{subsubsec:new-regime}).

\simpletitle{Adaptive variant} When calibration and deployment are separated in time and the distribution drifts, the exchangeability premise of~\eqref{eq:conformal-guarantee} weakens. We therefore adopt \ac{aci}~\cite{gibbs2021aci}, updating the operating quantile online from the static $q_c(\alpha)$,
\begin{equation}
	\label{eq:aci}
	\alpha_{t+1} \;=\; \alpha_t \,+\, \gamma\bigl(\alpha - \mathbbm{1}\{\text{false novelty at }t\}\bigr),
\end{equation}
with $\gamma\!>\!0$ a small step and the indicator observed on in-distribution windows. Its long-run average converges to $\alpha$ without exchangeability, so the guarantee holds asymptotically even where the finite-sample one does not apply. Computing this indicator online requires the true regime of each flagged window, which \frameworkx infers from the windows that follow: a gap window counts as a false novelty when a region accepts the next window again, and as a candidate novelty when the gap persists. Persistent gaps add to the count of recurring gap windows that, once it reaches $N_{\min}$, creates a new regime (\S\ref{subsubsec:new-regime}).

\simpletitle{Why a single mechanism} \frameworkx decides classification, ambiguity, and novelty with one calibrated~$\alpha$, whereas the alternatives need a separate threshold for each decision. Switching policies on a confidence threshold or a drift detector~\cite{hamadanian2023online,aio-icra}, as Oboe does with its change-point detector~\cite{akhtar2018oboe}, relies on a tuned threshold whose rate of wrong switches is unknown beforehand, whereas \frameworkx sets this rate with~$\alpha$, with a finite-sample or asymptotic (\ac{aci}) guarantee.

\subsection{Online Phase}
\label{subsec:online-phase}

\subsubsection{Regime Identification}
\label{subsubsec:regime-id}

A base classifier would assign $X_t$ to the regime of maximum \ac{gmrf} log-likelihood, $\arg\max_{c\in\mathcal{C}}\,\ell\ell(X_t,\Theta_c)$ (Eq.~\eqref{loglikelihood}). \frameworkx replaces this argmax with the \emph{conformal region-membership test}: $X_t$ is checked against every regime's acceptance region $R_c(\alpha)$ from Eq.~\eqref{eq:acceptance-region}, and the outcome is one of three cases.

\simpletitle{Admissible set} Given the current window $X_t$, \frameworkx computes the conformity score $s_c(X_t)$ of Eq.~\eqref{eq:conformity-score} for every regime and forms
\begin{equation}
\label{eq:valid-set}
\mathcal{V}(X_t) \;=\; \{\, c \in \mathcal{C} \;:\; s_c(X_t) \le q_c(\alpha) \,\} \;=\; \{\, c \in \mathcal{C} \;:\; X_t \in R_c(\alpha) \,\}.
\end{equation}
Computing $\mathcal{V}$ is $K$ quadratic forms plus $K$ comparisons (sub-microsecond), so the test adds negligible overhead making this technique suitable for real-time use.\footnote{Closed-loop network systems have hard actuation deadlines (chunk-level for \ac{abr}, $10$\,ms--$1$\,s for the O-RAN near-real-time control loop) and any window without timely decision would result in a control failure.}

\simpletitle{Assignment} \frameworkx assigns
\begin{equation}
\label{eq:mask-assign}%
\renewcommand{\arraystretch}{0.85}
c^* \;=\;
\begin{cases}
	c, & \mathcal{V}(X_t) = \{c\}, \\[1ex]
	\arg\min_{c\in\mathcal{V}(X_t)} s_c(X_t), & |\mathcal{V}(X_t)| \ge 2, \\[1ex]
	C_{\text{new}} \quad (\text{\S\ref{subsubsec:new-regime}}), & \mathcal{V}(X_t) = \emptyset.
\end{cases}
\end{equation}
The single~$\alpha$ governs all three outcomes: assignment, ambiguity (the $|\mathcal{V}(X_t)|\!\ge\!2$ case, whose calibrated overlap rate \frameworkx reports), and novelty ($\mathcal{V}(X_t)\!=\!\emptyset$, exactly the coverage gap~\eqref{eq:coverage} at the same~$\alpha$, so novelty is a logical condition on calibrated regions, not a separate threshold). When several regions accept, \frameworkx picks the smallest conformity score $s_c$ (the maximum-likelihood regime up to the per-regime $\log\det\Theta_c$ term). For a window assigned to $C_{\text{new}}$, \frameworkx records the novelty and hands control to the specialist with the smallest conformity score (\S\ref{subsubsec:new-regime}).

\subsubsection{New Regime Discovery}
\label{subsubsec:new-regime}
A deployed system must handle windows that belong to no learned regime. \frameworkx detects these \emph{deterministically}: by Eq.~\eqref{eq:mask-assign}, $\mathcal{V}(X_t)=\emptyset$ means $X_t$ lies outside every regime's acceptance region $R_c(\alpha)$, \ie inside the coverage gap $\mathcal{G}(\alpha)$ of Eq.~\eqref{eq:coverage}. The per-regime guarantee of Eq.~\eqref{eq:conformal-guarantee} bounds the false-novelty rate at $\alpha$ within each regime. As a window is flagged as novel only when it lies outside \emph{every} region, the marginal false-novelty rate is also at most~$\alpha$. In practice, we report the empirical false-novelty rate on chronologically held-out data in~\S\ref{subsec:regime-interpretation} and find it close to $\alpha$ in most cases.

\simpletitle{Anomaly vs.\ new regime} A single gap window is treated as a transient anomaly; a \emph{new regime} is persistent, recurrent novelty with stable structure. \frameworkx instantiates a candidate and trains a new specialist only once $N_{\min}$ recurring gap windows share a consistent predicate signature and are statistically homogeneous (one \ac{gmrf} fits them under a provisional region at the same~$\alpha$, and \ac{bic}/\ac{ticc} does not split them). $N_{\min}$ is the \emph{total occupancy} of the least-prevalent known regime (its prevalence times the horizon), so a candidate is at least as well-supported as the rarest modeled regime. Gaps that fail either test are logged as anomalies.

\simpletitle{Unseen windows and modularity} \frameworkx hands gap windows to the specialist of the nearest regime; the alternative is a safe default policy~\cite{rotman2020online}, which we compare in \S\ref{subsubsubsec:res-abr}. Adding a regime requires fitting one \ac{gmrf}, training one specialist, and calibrating one region, with no changes to the parameters of the deployed specialists. In contrast, a shared policy must be retrained or fine-tuned, which changes the parameters that also serve the known regimes and can degrade them.

\section{Experimental Setup}
\label{sec:experimental-seupt}

\subsection{Implementation in Specific Use Cases}
\label{subsec:implementation}
We implement \frameworkx for two regime-oriented use cases: \ac{abr} streaming and \ac{ran} scheduling and slicing. Next, we detail implementation, and evaluation methodology.

\subsubsection{ABR Streaming}
\label{subsubsubsec:impl-abr}
The problem is to select the bitrate of each video chunk to maximize \ac{qoe} under time-varying network conditions. Chunks of fixed playback duration are encoded at multiple discrete bitrate levels, and at each chunk request the \ac{drl} agent selects one of six levels. We adopt the Pensieve \ac{drl} formulation~\cite{mao2017pensieve}, in which the agent observes the current buffer occupancy, historical throughput, historical chunk download delay, the number of remaining chunks, and the sizes of the next chunks, and selects the bitrate that maximizes \ac{qoe} by trading off video quality, playback smoothness, and stability.

\simpletitle{Implementation} We use two 5G datasets. Lumos5G~\cite{narayanan2020lumos5g} has $67{,}764$ bandwidth measurements from commercial mmWave 5G, collected over $118$ experiments across four profiles (4G/5G $\times$ walking/driving); agents select among six bitrates from $20$ to $160$\,Mbps, and we split train/test $80/20$ within each profile. The Irish 5G traces~\cite{raca2020beyond} from a commercial operator are static ($100\%$ 5G) or driving ($\approx\!46\%$ 5G); we use a chronological $80/20$ split and six bitrates from $5$ to $160$\,Mbps (Appendix~\ref{app:abr-extra}). \ac{gp} agents follow the Pensieve methodology~\cite{mao2017pensieve}; \frameworkx identifies regimes from the \ac{abr} telemetry (throughput, download delay, buffer), three on Lumos5G ($c_1, c_2, c_3$) and two on the static Irish traces, and trains one agent per regime.

\simpletitle{Evaluation Methodology} On Lumos5G, we train the \ac{gp} agent for $100{,}000$ epochs and split the same budget across the three specialists. We also compare two baselines: \emph{(i)} \ac{gp}-CL, a \ac{cl} variant that fine-tunes \ac{gp} every $10$ videos with a \ac{kl} penalty against catastrophic forgetting~\cite{schwarz2018progress}; and \emph{(ii)} \ac{hl}, a single policy that receives the cluster identifier in its state. We test on $40$ held-out videos covering the four profiles. On Irish, we train the \ac{gp} for $48{,}000$ epochs and the two specialists for $24{,}000$ each.
We fix four claims before training, which are not specific to \ac{abr}: (A)~parity with a single policy when the policy observes the regime; (B)~a gain when it does not; (C)~robustness on the unseen driving profile, never used for training; and (D)~detection of this profile. We test them with three seeds per model (Appendix~\ref{app:abr-extra}).

\subsubsection{RAN Scheduling and Slicing}
\label{subsubsubsec:impl-ran}
We build on~\cite{tmc-coloran-wines}, which develops a \ac{drl} agent for \ac{ran} slicing and scheduling in an Open \ran system with two \ac{gnb} slices: \emph{(i)} \ac{embb} and \emph{(ii)} \ac{urllc}. For each slice, the agent observes a per-\ac{ue} state of \txbrate, \txpkts, and \dlbuff (in bytes) and selects both a slicing policy (the number of \acp{prb}) and a scheduling policy among round-robin, waterfilling, and proportional fair.

\simpletitle{Implementation} We use the open-source \openrangym framework~\cite{openrangym} to deploy a softwarized \ac{ran} with a cellular \ac{bs} serving up to 6~\acp{ue} on Colosseum. The cellular protocol stack of \ac{bs} and \acp{ue} is based on the srsRAN software~\cite{gomez2016srslte}. We implement the \frameworkx's offline component as an rApp and the \frameworkx's online component as an xApp. Appendix~\ref{app-sec:ran-impl} fully describes the implementation.

\simpletitle{Evaluation Methodology} We first run an extensive real-world data-collection campaign on Colosseum worth $419$~hours and $380$~GB to identify regimes and train the \ac{gp} and specialized \ac{drl} agents (details in Appendix~\ref{app-sec:ran-platform}). Labels $a_1$, $a_2$, $a_3$ denote the agents trained for clusters $c_1$, $c_2$, $c_3$; we also apply each outside its own regime, whereas $a_{123}$ is the switching strategy that uses each agent only in its matching regime. We train \ac{gp} for $4{,}820$ epochs, about one third of the epochs of each specialist ($13{,}830$--$16{,}860$) and one ninth of the three specialists together. As the mean training reward of \ac{gp} keeps rising until $\approx10$k epochs (Appendix~\ref{app-sec:training-gp-spec-agents}), we also train a general-purpose agent with the same pipeline and data for $14{,}550$ epochs (\ac{gp}-L), \ie $95\%$ of the mean specialist budget, to separate the effect of specialization from that of training length. In all \ac{ran} experiments, $a_{123}$ hands control to the specialist of the active regime at the boundaries of the traffic schedule, \ie with \emph{oracle} selection. Hence, these experiments measure the value of specialization without selection errors, which we evaluate separately (\S\ref{subsec:online-selection}). For validation, we run experiments worth $46$~hours of live traffic and $62$~GB (telemetry of the agent's environment, state, and actions, and the \acp{ue}' \acp{kpi}); Appendix~\ref{app-sec:exp-config} details the experimental configuration.

\subsection{Evaluation Criteria}
\label{subsec:eval-criteria}
Our evaluation tests three criteria:
\begin{enumerate}[label=$\bullet$ \textit{Criterion\,\arabic*:}, ref=\textit{Criterion\,\arabic*}, wide=0\parindent, listparindent=0pt, align=left]
\item \label{cr:1} specialized agents outperform \ac{gp} agents (trained simultaneously on all contexts) \emph{within} their own regime and \emph{degrade} outside it, so the gains stem from regime-policy alignment, not added \emph{inference} capacity (a single specialist of the \ac{gp}'s size is active per regime), and correct online identification is essential;
\item \label{cr:2} \frameworkx's specialists sustain performance on the demanding regimes where continual learning (\ac{gp}-CL) degrades, and a new regime is added by training one specialist without changing the deployed ones, which a single shared policy (HL) cannot offer;
\item \label{cr:3} \frameworkx \textit{efficiently} flags novel observations that fall outside known regimes.
\end{enumerate}

\section{Experimental Evaluation}
\label{sec:experiments}
We first present the interpretation of the \frameworkx's identified regimes and then present the findings of testing its impact across \ac{abr} streaming and \ac{ran} scheduling and slicing. 

\subsection{Regime Interpretations}
\label{subsec:regime-interpretation}
Table~\ref{tab:maat-full-results} shows the complete symbolic analysis of regime characteristics and transitions for the optimal number of regimes found in the four networking use cases. \frameworkx not only characterizes each regime with useful summaries, but it also enables the analysis of what caused regime changes. For example, in \ac{abr} the triggers show a \emph{hysteresis loop} in throughput dynamics: a session leaves the ``Good'' regime either gradually, via the ``Transitional'' regime ($c_3\!\to\!c_1$, $54\%$), or suddenly to ``Poor'' ($c_3\!\to\!c_2$, $46\%$), yet, it always recovers in a single jump straight from ``Poor'' back to ``Good'' ($c_2\!\to\!c_3$, throughput \textsc{low}$\to$\textsc{high}, $100\%$). This asymmetry underscores that when the bottleneck is cleared, the policy restores throughput all at once, which is the desired behavior.

\begin{table*}[t]
\centering
\caption{Regime interpretations (share of training windows in parentheses) and the conformal region's false-novelty rate at $\alpha=0.05$ (static and \ac{aci})}%
\label{tab:maat-full-results}%
\vspace*{-2ex}%
\begin{minipage}[t]{0.58\textwidth}\centering
	\resizebox{\linewidth}{!}{%
		\footnotesize
		\setlength{\tabcolsep}{4pt}
		\begin{tabular}{@{}ll l cc@{}}
			\toprule
			\textbf{Use case} & \textbf{Regime (\%)} & \textbf{Symbolic description} & \textbf{Static} & \textbf{\ac{aci}} \\
			\midrule
			\multirow{3}{*}{\textbf{5G ABR}}
			& $c_1$ Transitional (53.8) & tput\,MED, delay\,HIGH, buf\,MED & 0.065 & 0.058 \\
			& $c_2$ Poor (7.4)          & tput\,LOW, delay\,HIGH, buf\,LOW & 0.047 & 0.046 \\
			& $c_3$ Good (38.8)         & tput\,HIGH, delay\,LOW, buf\,HIGH & 0.065 & 0.049 \\
			\midrule
			\multirow{3}{*}{\textbf{Madrid}}
			& $c_1$ High load (16.6)    & TBS\,HIGH, PRB\,HIGH, users\,HIGH & 0.054 & 0.050 \\
			& $c_2$ Low load (45.3)     & TBS\,LOW, PRB\,LOW, users\,LOW & 0.016 & 0.049 \\
			& $c_3$ Moderate (38.0)     & TBS\,HIGH, PRB\,MED, users\,HIGH & 0.028 & 0.050 \\
			\midrule
			\multirow{2}{*}{\textbf{Zindi}}
			& $c_1$ High load (60.5)    & DL\,HIGH, PRB\,HIGH, MR\,HIGH & 0.056 & 0.051 \\
			& $c_2$ Low activity (39.5) & DL\,LOW, PRB\,LOW, MR\,LOW & 0.020 & 0.051 \\
			\midrule
			\multirow{3}{*}{\shortstack[l]{\textbf{LENS}\\\textbf{Victoria}}}
			& $c_1$ Moderate (35.0)     & RTT/OWD/IPDV mid & 0.040 & 0.048 \\
			& $c_2$ Degraded (3.9)      & RTT/OWD/IPDV high (handovers) & 0.058 & 0.050 \\
			& $c_3$ Optimal (61.1)      & RTT/OWD/IPDV low (stable) & 0.040 & 0.047 \\
			\bottomrule
	\end{tabular}}%
	\\[2pt]{\footnotesize (a) Per-regime symbolic descriptions and conformal coverage}
\end{minipage}\hfill
\begin{minipage}[t]{0.40\textwidth}\centering
	\resizebox{\linewidth}{!}{%
		\footnotesize
		\begin{tabular}{@{}lll@{}}
			\toprule
			\textbf{Use case} & \textbf{Transition} & \textbf{Primary trigger} \\
			\midrule
			\multirow{4}{*}{\textbf{5G ABR}}
			& $c_1\!\to\!c_2$ & \texttt{tput} MED$\to$LOW (67\%) \\
			& $c_2\!\to\!c_3$ & \texttt{tput} LOW$\to$HIGH (100\%) \\
			& $c_3\!\to\!c_1$ & \texttt{tput} HIGH$\to$MED (54\%) \\
			& $c_3\!\to\!c_2$ & \texttt{tput} HIGH$\to$LOW (46\%) \\
			\midrule
			\multirow{3}{*}{\textbf{Madrid}}
			& $c_2\!\to\!c_3$ & \texttt{nof\_prb} LOW$\to$MED (38\%) \\
			& $c_3\!\to\!c_1$ & \texttt{users} LOW$\to$MED (36\%) \\
			& $c_1\!\to\!c_2$ & \texttt{nof\_prb} HIGH$\to$LOW (50\%) \\
			\midrule
			\textbf{Zindi} & $c_1\!\leftrightarrow\!c_2$ & binary switch (0.1--0.7\%) \\
			\midrule
			\multirow{3}{*}{\shortstack[l]{\textbf{LENS}\\\textbf{Victoria}}}
			& $c_1\!\leftrightarrow\!c_2$ & latency MED$\leftrightarrow$HIGH (67--80\%) \\
			& $c_3\!\to\!c_1$            & latency MED$\leftrightarrow$LOW (67\%) \\
			& $c_3\!\leftrightarrow\!c_2$ & optimal/degraded jump (20--33\%) \\
			\bottomrule
	\end{tabular}}%
	\\[2pt]{\footnotesize (b) Transition triggers (\emph{why} a regime changes)}
\end{minipage}
\vspace*{0.4ex}

\begin{minipage}{\textwidth}
	\footnotesize\RaggedRight \textbf{Levels}: LOW $<$P33, MED P33--P66, HIGH $\geq$P66 per variable. \textbf{Triggers}: \texttt{var} A$\to$B ($p\%$) = that level change precedes $p\%$ of the transitions. TBS = transport block size; PRB = physical resource block; DL = downlink; MR = measurement reports; OWD/IPDV = one-way delay / IP delay variation.\par
\end{minipage}
\vspace*{-2ex}
\end{table*}

\simpletitle{Coverage under chronological calibration} A deployment calibrates on the past and runs on the future, so we calibrate on the early $50\%$ of each trace and score the late $50\%$. The bound holds in $6$ of the $11$ regimes (Static column); in the other five the false-novelty rate exceeds $\alpha$ by at most $0.015$, because these regimes drift between the two halves (the large Good and high-load regimes shift gradually, Transitional lies between the others) or, for LENS Degraded ($3.9\%$ of windows), have too few calibration samples. With the online update of Eq.~\eqref{eq:aci} ($\gamma\!=\!0.01$, \ac{aci} column), coverage is restored in four of these five cases; only 5G~ABR Transitional, which drifts most and receives the fewest in-regime updates, stays above. \ac{aci} also raises regimes well below $\alpha$ (Madrid Low and Moderate load, Zindi Low activity, $0.016$--$0.028$) to $0.049$--$0.051$ without changing the detector. At $\alpha\!=\!0.05$, $76\%$ of the held-out \ac{abr} windows fall in one region, $22\%$ in several, and $2\%$ in none; Appendix~\ref{app:sensitivity} reports the trade-offs for $\alpha\in[0.01,0.20]$ and $N_{\min}$.

\subsection{Results on ABR Streaming}
\label{subsubsubsec:res-abr}

\begin{figure}[tb]
\centering
\begin{minipage}[b]{0.49\textwidth}
	\centering%
	\includegraphics[width=.56\linewidth,keepaspectratio]{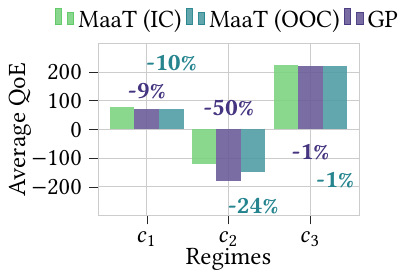}%
	\hfill
	\includegraphics[width=.41\linewidth,keepaspectratio]{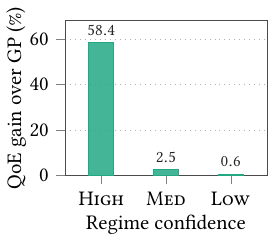}%
	\vspace*{-1ex}%
	\acmcaption{Where \frameworkx's \ac{qoe} gain concentrates on Lumos5G: by regime, in-context (IC) beats GP and out-of-context (OOC) (left); the gain grows with regime confidence (right).}%
	\label{fig:abr-qoe-comparison}%
\end{minipage}\hfill
\begin{minipage}[b]{0.50\textwidth}
	\centering%
	\includegraphics[width=\linewidth,keepaspectratio]{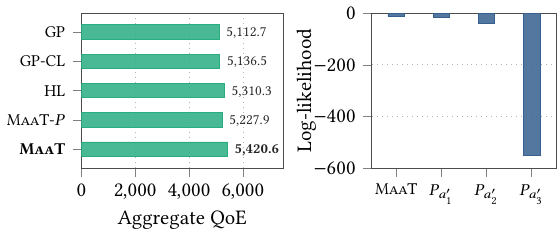}%
	\vspace*{-1ex}%
	\acmcaption{Left: total \ac{qoe} score of all strategies. Right: Log-likelihood confidence when one specialized model is unavailable (\frameworkx-$P_{a_1'}$ denotes model $a_1$ missing).}%
	\label{fig:abr-performance-hierarchy}%
\end{minipage}%
\vspace*{-3ex}%
\end{figure}

On Lumos5G, the held-out videos are dominated by the Good regime ($83\%$ of the windows, against $39\%$ in training), which a single policy already handles well, so the gain of \frameworkx concentrates on the transitional and poor conditions. The Irish 5G traces show that specialization is effective when the regime is not observable from the policy's own input.

\simpletitle{Findings Supporting \ref{cr:1}} In-context specialists outperform \ac{gp} in every regime (Figure~\ref{fig:abr-qoe-comparison}, left), most in the rare $c_2$ (poor conditions), where \ac{gp} shows a $50\%$ \ac{qoe} drop due to underfitting a regime with few traces. When a regime is rare, a single policy spends little of its training on it and underfits it, whereas a specialist is trained on that regime alone. Applied out of context, specialists \ac{qoe} drop $10.4\%$, $24.4\%$, and $1.3\%$ in $c_1$, $c_2$, and $c_3$: correct online identification, not training-set composition, is key to performance. This advantage holds against the \ac{gp} trained with the budget of the original pipeline: a \ac{gp} retrained with the pipeline of the baselines in Appendix~\ref{app:abr-extra} reaches the \ac{qoe} of \frameworkx within $2\%$ overall, and achieves a higher \ac{qoe} than \frameworkx on the $14$ videos with $\geq\!10\%$ non-dominant conditions, although not significantly ($p\!=\!0.09$). The advantage tracks classification confidence (Figure~\ref{fig:abr-qoe-comparison}, right). Grouped in three by how well they fit their regime (log-likelihood), windows show a gain over \ac{gp} of $58\%$ in the best-fitting group and of $2.5\%$ and $0.6\%$ in the others ($6.0\%$ overall); the best-fitting windows are mostly poor and transitional ($c_2$, $c_1$), where \ac{qoe} is low and the matched specialist helps most.

\simpletitle{Findings Supporting \ref{cr:2}} Figure~\ref{fig:abr-performance-hierarchy} (left) reports aggregate \ac{qoe} over all $40$ test videos: \frameworkx ($5{,}420.6$) leads GP ($5{,}112.7$), GP-CL ($5{,}136.5$), and HL ($5{,}310.3$). Per-video \ac{qoe} varies widely across the four network configurations, so we compare each pair on the same $40$ videos. The gain over the regime-blind GP and GP-CL is \emph{regime-conditional}: per video it grows with the share of transitional/poor chunks (Spearman $\rho\!=\!0.36$ and $0.37$, $p\!<\!0.025$), reaching $+22$ \ac{qoe}/video on the $14$ videos with $\ge\!10\%$ non-dominant conditions ($12$/$14$ improved, one-sided $p\!=\!0.04$), while sitting at parity on homogeneous Good-dominated videos. \frameworkx achieves a higher \ac{qoe} than \ac{hl} on $28$ of the $40$ videos, but its total \ac{qoe} is only $2\%$ higher. Beyond \ac{qoe}, \frameworkx removes its rigidity: any new regime forces \ac{hl} to retrain the entire policy network, whereas \frameworkx trains and deploys each specialist independently.

\frameworkx's routing is skewed: of $6{,}240$ held-out windows, the Good specialist serves $83\%$ ($+3\%$ \ac{qoe} over \ac{gp}), and the gain concentrates on the $17\%$ served by the Transitional and Poor specialists.

\begin{figure}[tb]
\centering
\includegraphics{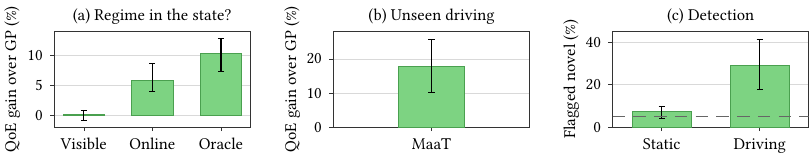}%
\vspace*{-2ex}%
\caption{Analysis on Irish 5G traces. (a)~\ac{qoe} gain over \ac{gp} with the regime visible in the state and hidden from it (online and oracle selection). (b)~Unseen driving profile. (c)~Windows flagged novel; dashed: $\alpha$. Whiskers: min--max over $3$ seeds in (a, b); $95\%$ bootstrap interval over traces in (c).}
\label{fig:irish}
\vspace*{1ex}%
\includegraphics{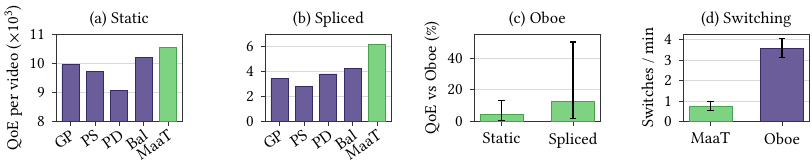}%
\vspace*{-2ex}%
\caption{Analysis on Irish 5G traces. (a, b)~\ac{qoe} per video of \ac{gp}, single policies trained with Plume-Static (PS), Plume-Dynamic (PD) and equal sampling per regime (Bal), and \frameworkx. (c)~\ac{qoe} gain of \frameworkx over Oboe and (d)~configuration changes per minute. Whiskers in (c, d): $95\%$ bootstrap intervals over traces.}
\label{fig:irish-baselines}
\vspace*{-3ex}%
\end{figure}

\simpletitle{When specialization helps} Figure~\ref{fig:irish} summarizes the results on the Irish 5G traces, where \ac{ticc} finds two dominant regimes: a high-throughput one (median $130$\,Mbps in $37\%$ of the windows) and a low-throughput one (median $20$\,Mbps in $57\%$ of the windows). The specialists are trained on the static traces, with the multi-task method Distral~\cite{teh2017distral} in the standard state and with \ac{ppo} alone, as \ac{gp}, in the hidden-regime setting (Appendix~\ref{app:abr-extra}). With the standard state, the policy observes the past throughput, from which it can tell the regimes apart, and on the static test traces \frameworkx performs on par with a single policy (Figure~\ref{fig:irish}a, Visible). When this history is removed from the state of every policy (as for controllers that observe only the buffer), \frameworkx improves \ac{qoe} by $5.9\%$, and by $10.4\%$ with oracle selection, \ie the specialist of the true \ac{ticc} regime. On the unseen driving profile, never used for training, \frameworkx improves \ac{qoe} by $17.7\%$ over the \ac{gp} trained on the same static traces (Figure~\ref{fig:irish}b). Finally, \frameworkx flags $29\%$ of the driving windows as novel against $7\%$ of the static ones, and $5.4\%$ of the windows before a static-to-driving change (Figure~\ref{fig:irish}c). With the regime hidden, \frameworkx also outperforms single policies trained with better trace sampling, \ie Plume's prioritized sampling~\cite{patel2024gelato} (PS, PD) and equal sampling per regime (Bal), on static and spliced sessions (Figure~\ref{fig:irish-baselines}a,b; Lumos5G in Appendix~\ref{app:abr-extra}).

\simpletitle{Comparison with Oboe} We reimplement Oboe~\cite{akhtar2018oboe} (Appendix~\ref{app:oboe}) and give both selectors the same experts, one discount of the \ac{mpc} algorithm RobustMPC~\cite{yin2015control} per regime. On Irish, \frameworkx's selection (MaaT-MPC) improves \ac{qoe} by $4.4\%$ on static and $12.8\%$ on spliced sessions (Holm $p\!=\!0.05$) while switching $0.7$ times per minute against $3.6$ for Oboe (Figure~\ref{fig:irish-baselines}c,d). Over all seven test sets, \frameworkx is never significantly worse and is better when pooled (Stouffer $p\!=\!0.025$, Table~\ref{tab:oboe}). With the same \ac{drl} specialists, the two perform within $\pm8\%$ (not significant). Hence, with the same RobustMPC configurations, \frameworkx's selection matches or exceeds Oboe's and, in addition, flags unseen conditions; with the same \ac{drl} specialists, Oboe's selection is better on the driving traces of the Lumos5G replication (Appendix~\ref{app:abr-extra}).

\simpletitle{Findings Supporting \ref{cr:3}} To simulate a new regime, we remove one specialist at a time. The more distinct the removed regime, the more of its windows fall outside the remaining regions: \frameworkx flags the missing Good regime almost perfectly (F1 $0.98$) and the Transitional one well (F1 $0.83$), whereas it detects the Poor one poorly (F1 $0.14$) because this regime overlaps with both others. Notably, neighboring specialists serve these windows within $4\%$ of the \ac{qoe} of the matched specialist, and partial \frameworkx remains $2.25\%$ above \ac{gp} (Figure~\ref{fig:abr-performance-hierarchy}).

\simpletitle{Comparing against learned routers} A gating classifier (an \ac{mlp} with two layers of $64$ units) achieves the same \ac{qoe} as \frameworkx ($p\!\ge\!0.32$). However, when we remove a regime, it assigns all $2{,}980$ windows of that regime to one of the remaining specialists without any warning, which lowers \ac{qoe} by up to $8.2\%$; \frameworkx flags these windows as novel. We therefore also compare against routers with a rejection option, set to the same $5\%$ false-novelty rate~\cite{hendrycks2017baseline,lee2018simple,sadinle2019least}. \frameworkx detects unseen regimes best on Irish and on the Lumos5G replication, whereas on the original Lumos5G set the detector of Lee et al.\ is better (\ac{auroc} $0.94$ against $0.60$, Table~\ref{tab:routers}); the Mahalanobis distance outperforms the Euclidean distance on every dataset. Handing gap windows to a safe default policy~\cite{rotman2020online} is never significantly better than \frameworkx's nearest-specialist rule (Appendix~\ref{app:routers}). Hence, the advantage of the conformal design lies in a calibrated false-novelty rate obtained from the regime model itself, rather than in uniformly better detection.

\subsection{Results on RAN Scheduling and Slicing}
\label{subsubsec:results-ran}
We now elaborate on findings supporting \ref{cr:1}, \ref{cr:2}, and \ref{cr:3}.

\begin{figure*}[tb]
\centering
\begin{minipage}[b]{0.44\textwidth}
	\centering
	\includegraphics[width=\linewidth,keepaspectratio]{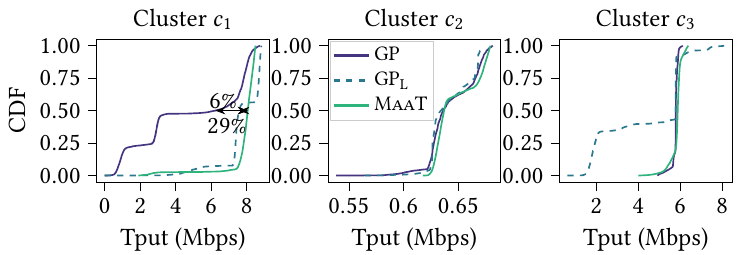}%
	\vspace*{-2ex}%
	\acmcaption{MAC-layer \ac{embb} throughput of \ac{gp}, \ac{gp}-L, and \frameworkx's specialists ($a_{123}$)}%
	\label{fig:cdf-throughput}%
\end{minipage}\hfill 
\begin{minipage}[b]{0.55\textwidth}
	\centering
	\subfloat[Tput (Mbps)~\label{fig:th-mac}]{%
		\includegraphics[width=.325\linewidth,keepaspectratio]{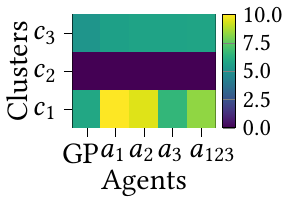}}%
	\,%
	\subfloat[Fairness~\label{fig:fairness}]{%
		\includegraphics[width=.325\linewidth,keepaspectratio]{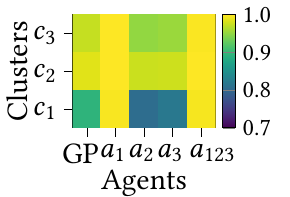}}%
	\,%
	\subfloat[CoV~\label{fig:cov}]{%
		\includegraphics[width=.325\linewidth,keepaspectratio]{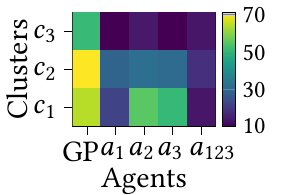}}%
	\vspace*{-2ex}%
	\Description{Main results on median performance, variability and fairness}%
	\caption{Median performance, fairness, and variability}%
	\label{fig:main-results}%
\end{minipage}%
\vspace*{-3ex}%
\end{figure*}

\simpletitle{Findings supporting \ref{cr:1}} Figure~\ref{fig:cdf-throughput} shows the per-regime \ac{embb} throughput of \ac{gp}, $a_{123}$, and \ac{gp}-L, a general-purpose agent trained with equal budget of the specialists (Appendix~\ref{app-sec:training-gp-spec-agents}). On $c_1$, $a_{123}$ achieves a median throughput of $8.1$~Mbps against $6.2$~Mbps for \ac{gp}, \ie $29\%$ more, and avoids the low-throughput mode in which \ac{gp} spends $10\%$ of the time below $1$~Mbps. Longer training removes this mode and raises the median throughput of \ac{gp}-L by $22\%$ over \ac{gp}, yet the median throughput of $a_{123}$ is still $6\%$ higher. On $c_2$, the three agents achieve the same median throughput, as any policy meets the light demand. On $c_3$, they also achieve the same median throughput, but \ac{gp}-L alternates every second between $39$ and $9$ \acp{prb} for the \ac{embb} slice, which leaves $33\%$ of its samples below $3$~Mbps, against none for \ac{gp} and $a_{123}$. Longer training thus explains part of the advantage of $a_{123}$ over \ac{gp} on $c_1$, but not all of it. The median \ac{embb} throughput of $a_{123}$ improves that of \ac{gp}-L by $5\%$ on $c_1$ and $34\%$ on $c_3$, and is on par on $c_2$. $a_{123}$ achieves a higher median throughput than \ac{gp}-L in every setting, by $2$--$17\%$, except with traffic profile~3 and $6$~\acp{ue}, where \ac{gp}-L drops to $1.2$~Mbps on $c_3$ against $5.8$~Mbps for $a_{123}$.

Figure~\ref{fig:main-results} reports all $5$ agents per regime; element ``GP-$c_1$'' is the median throughput \ac{gp} delivers on a profile matching $c_1$.\footnote{Median across all \acp{ue} in an experiment, then across experiments.} $a_{123}$ always beats \ac{gp}, which, trained across all dynamics, settles on a highly variable or overly conservative policy, and each specialist wins only in its own regime (\eg $a_1$ on $c_1$, with $9.69$ against $6.05$~Mbps for \ac{gp}; $a_{123}$ reaches $8.13$~Mbps, $+35\%$). $a_{123}$ is fairer than \ac{gp} (Jain's index, Figure~\ref{fig:fairness}; all agents are fair on the light $c_2$) and has lower throughput variability in all settings (\ac{cov}, Figure~\ref{fig:cov}).

\begin{figure}[tb]
\begin{minipage}[b]{0.495\columnwidth}
	\centering
	\includegraphics[width=\linewidth,keepaspectratio]{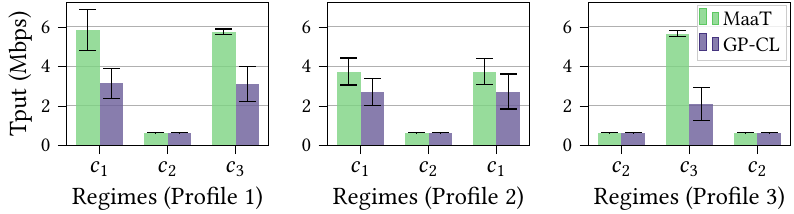}%
	\vspace*{-2ex}%
	\acmcaption{Comparing median throughput of \frameworkx's specialized agents against continual learning}%
	\label{fig:maat_vs_cl}%
\end{minipage}\hfill
\begin{minipage}[b]{0.495\columnwidth}
	\centering
	\includegraphics[width=\linewidth,keepaspectratio]{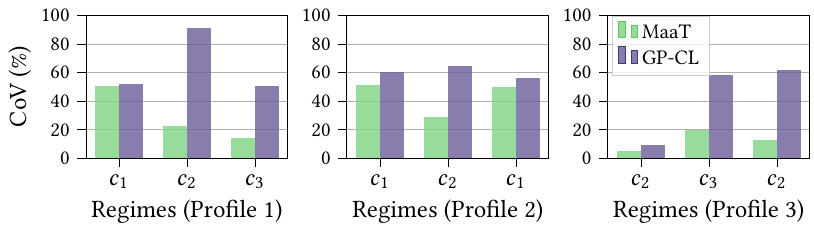}%
	\vspace*{-2ex}%
	\acmcaption{Comparing throughput variability of \frameworkx's specialized agents against continual learning}%
	\label{fig:maat_vs_cl_cov}%
\end{minipage}%
\vspace*{-1ex}%
\end{figure}

\simpletitle{Findings supporting \ref{cr:2}} Across three profiles (Appendix~\ref{app-sec:exp-config}), \frameworkx's specialists deliver $1.4\times$ to $2.7\times$ the median throughput of GP-CL on the demanding regimes ($5.66$ against $2.09$~Mbps on $c_3$) and are at parity on the light $c_2$, with lower variability (Figures~\ref{fig:maat_vs_cl} and~\ref{fig:maat_vs_cl_cov}). Adapting one shared policy online re-explores at every shift and overwrites earlier regimes, which a frozen specialist per regime avoids; incorporating a regime trains one specialist and leaves the deployed ones' parameters untouched, whereas GP-CL, HL, and \ac{gp} re-fit a shared policy.

\simpletitle{Findings supporting \ref{cr:3}} On $10{,}012$ windows of \ref{d3}, we drop one load regime at a time and treat it as unseen. The false-novelty rate stays at the chosen level ($0.047$--$0.051$ at $\alpha\!=\!0.05$), which confirms that the guarantee holds on real \ac{ran} data. Detection power follows regime distinctness: it reaches $0.92$ for the most separated regime and $\sim\!0.30$ for two adjacent ones. In contrast, an uncalibrated log-likelihood threshold yields false-novelty rates up to $0.11$, and a gating classifier trained on the surviving regimes abstains on none of the dropped-regime windows ($0.82$--$1.00$ mean confidence).

\subsection{Results on Online Selection}
\label{subsec:online-selection}

\begin{table}[tb]
\centering
\caption{Online selection: Acc.: chunks served by the reference specialist (\%); Lat.: median detection delay (s); Miss: undetected changes (\%); Sw.: switches/min; Lost: \ac{qoe} lost to wrong or late choices (\%). Oboe-Select~\cite{akhtar2018oboe} maps conditions to specialists with a table built on synthetic traces, as Oboe, or on segments of real traces.}
\label{tab:online-selection}
\vspace*{-2ex}
\footnotesize
\setlength{\tabcolsep}{3.2pt}
\begin{tabular}{@{}lrrrrrcrrrrr@{}}
	\toprule
	& \multicolumn{5}{c}{\textbf{Lumos5G}} & & \multicolumn{5}{c}{\textbf{Irish static}} \\
	\cmidrule{2-6}\cmidrule{8-12}
	\textbf{Technique} & Acc.$\uparrow$ & Lat.$\downarrow$ & Miss$\downarrow$ & Sw.$\downarrow$ & Lost$\downarrow$ & & Acc.$\uparrow$ & Lat.$\downarrow$ & Miss$\downarrow$ & Sw.$\downarrow$ & Lost$\downarrow$ \\
	\midrule
	\frameworkx                          & $91.7$ & $1.0$  & $0$    & $1.2$ & $-0.1$ & & $85.3$ & $9.5$  & $1.5$  & $1.3$ & $4.5$ \\
	Oboe-Select, synthetic              & $53.8$ & $4.5$  & $57.1$ & $2.9$ & $0.7$  & & $64.9$ & $7.0$  & $13.2$ & $2.4$ & $4.0$ \\
	Oboe-Select, real segments          & $59.8$ & $16.0$ & $50.0$ & $2.3$ & $0.4$  & & $54.1$ & $15.0$ & $32.4$ & $1.1$ & $4.5$ \\
	Pensieve-based~\cite{akhtar2018oboe} & $60.3$ & $6.0$  & $44.4$ & $2.6$ & $-0.5$ & & $81.4$ & $6.5$  & $0$    & $3.9$ & $3.4$ \\
	\bottomrule
\end{tabular}
\vspace*{-3ex}
\end{table}

We compare the online regime selection choices with a reference, \ie \ac{ticc} computed offline on each Lumos5G session and the \ac{ticc} regime of each trace second on Irish. Table~\ref{tab:online-selection} shows that \frameworkx is the most accurate selector among those using the same specialists, detects transitions within a median of $1$\,s (Lumos5G) and $9.5$\,s (Irish),\footnote{The latency is higher on Irish because its reference regime comes from the trace rather than from \frameworkx's own telemetry, so \frameworkx must observe most of an $8$-chunk window of the new condition before switching.} and switches less often than the other selectors, except Oboe-Select with real segments on Irish, which misses $32\%$ of the transitions. Wrong or late selections do not incur \ac{qoe} drop on Lumos5G and $4.5\%$ on Irish, in line with the gap between online and oracle selection. Accuracy is $98.6\%$ when one region accepts a window ($76\%$ of the cases) and drops to $67\%$ when several regions accept it ($22\%$ of the cases).

\section{Discussion and Limitations}
\label{sec:disc}
\simpletitle{When \frameworkx helps} Specialization is effective when the regime is not observable from the policy's own input, which is common in network control: on \ac{ran}, the xApp acts on a short window of per-slice \acp{kpi}, whereas the regimes reflect cell-level load over minutes. In \ac{abr}, we isolate this effect in the Irish dataset by removing the throughput history from the state. When the policy observes the features that define the regimes, \frameworkx is within $2\%$ of a well-trained single policy, and its value is in a calibrated false-novelty rate and fast selection rather than in a \ac{qoe} gain (Appendix~\ref{app:regime-ablation}).

\simpletitle{Limitations} Our study has three limitations. \textit{First}, \frameworkx assumes that conditions recur (\S\ref{subsec:clust-exists}); if not, learning within the flow~\cite{tian2026policycache} is preferable. \textit{Second}, adding a specialist for a new profile leaves the known profiles unchanged but does not significantly improve \ac{qoe} (Appendix~\ref{app:lifecycle}). \textit{Third}, when a specialist is missing, the nearest-specialist rule can pick a poor substitute (Appendix~\ref{app:routers}).

\simpletitle{Operational considerations} Selection takes under $0.5$~ms on one CPU core, within the budget of the near-real-time \ac{ric}; the offline phase runs once on historical data.

\section{Related Work}
\label{sec:rel-works}

\simpletitle{Specialization by network condition} There exists a family of frameworks that specialize by condition and adapt online like \frameworkx. CS2P fits one hidden Markov throughput predictor per session cluster~\cite{sun2016cs2p}, and Pytheas learns the best decision per session group~\cite{jiang2017pytheas}. With a focus on \ac{abr}, the closest to our work is Oboe~\cite{akhtar2018oboe}, which pre-computes the best parameters of one \ac{abr} algorithm per throughput condition and looks them up when Bayesian change-point detection signals a change. \frameworkx differs from Oboe in three aspects: \textit{(i)}~\emph{regime identification}, as Oboe relies on a hand-picked pair of throughput statistics on a grid, whereas \frameworkx learns regimes from multivariate telemetry and describes each of them symbolically; \textit{(ii)}~\emph{specialization}, as Oboe tunes the parameters of one algorithm per condition, whereas \frameworkx keeps one trained policy per regime; and \textit{(iii)}~\emph{online adaptation}, as Oboe always returns a configuration and its detector has its own thresholds, whereas the selection of \frameworkx is governed by one calibrated $\alpha$ and can answer that no regime matches. In the latter case, Rotman et al.~\cite{rotman2020online} hand control of a learned policy to a safe default. Finally, PolicyCache~\cite{tian2026policycache} learns and switches congestion-control policies within a flow without assuming recurrence, and is preferable where this assumption fails.

\simpletitle{Meta-, transfer-, hierarchical, and continual RL} Meta-RL~\cite{finn2017meta-rl,duan2016rl2,rakelly2019pearl,zintgraf2021varibad}, policy reuse~\cite{yang2020efficient}, hierarchical RL~\cite{nachum2018hierarchical}, and curricula~\cite{cang2022genet} learn to adapt or decompose the task, while continual learning~\cite{kirk2017ecw,schwarz2018progress,hamadanian2022reinforcement} trades adaptation against forgetting. \frameworkx instead classifies recurring regimes to select a frozen specialist, and is complementary to these methods.

\simpletitle{Change-point and regime-switching models} Bayesian change-point detection~\cite{adams2007bocpd}, Markov regime switching~\cite{hamilton1989regime}, and hidden-mode RL~\cite{dasilva2006context} share the premise of few recurring regimes; \frameworkx adds an interpretable \ac{gmrf} fingerprint of each regime, a finite-sample guarantee on the decision, and the ability to report that a window does not match known regimes.

\simpletitle{Network-Specific RL Controllers} Domain-specific RL optimizes network objectives directly: congestion control (PCC-RL~\cite{jay2019deep}), \ac{abr} streaming (Puffer~\cite{yan2020puffer}, Gelato~\cite{patel2024gelato}), short-timescale reconfiguration~\cite{ge-chroma-mobicom23} or history-driven control (Auric~\cite{auric}, Configanator~\cite{naseer2022configanator}), and, in mobile networks, scheduling and spectrum access~\cite{naparstek2018deep,tmlcn-mmimo-paper,zhang2022reinforcement}, resource allocation and slicing~\cite{vrain-andres-mobicom19,twc-23-drl-resourcealloc,tmc-coloran-wines,commag-aioran-wines,li2020lstm}, mobility management~\cite{ho2022joint,ma2020aesmote}, and anomaly detection~\cite{ma2020aesmote,CAMINERO201996}. These works learn average control policies; \frameworkx instead enables regime-oriented control.

\simpletitle{Explainability for Systems} Explainers of learned controllers~\cite{zili-interpret-sigcomm20,jacobs2022trustee,explora,patel2025agua,pmlr-v80-verma18a,landajuela2021discovering,symbxrl,sia} describe what a policy does; \frameworkx describes the regime in which downstream RL controllers operate.

\section{Conclusions}
\label{sec:conc}
In this paper, we presented \frameworkx, which discovers recurring regimes, describes them symbolically, and classifies observations in real time under one calibrated error rate. Our results show that per-regime \ac{drl} specialists match or outperform general-purpose, continual-learning, and regime-conditioned policies in \ac{abr} and \ac{ran} control. The benefits are larger where the regime is not observable from the policy's own input.

\section*{Acknowledgments}
This work has been partially supported by project \mbox{Agile-6G} (PID2024-163089NB-I00) funded by MICIU/AEI/10.13039/501100011033 and by project \mbox{TUCAN6-CM} (TEC-2024/COM-460), funded by the Madrid Regional Government, ORDEN 5696/2024. C. Fiandrino is a Ramón y Cajal awardee (RYC2022-036375-I) funded by MCIU/AEI/10.13039/501100011033 and the ESF+. This article is also based upon work partially supported by the U.S. NSF under award TI-2449452 and by OUSD(R\&E) through Army Research Laboratory Cooperative Agreement Number W911NF-24-2-0065. The views and conclusions contained in this document are those of the authors and should not be interpreted as representing the official policies, either expressed or implied, of the Army Research Laboratory or the U.S. Government. The U.S. Government is authorized to reproduce and distribute reprints for Government purposes notwithstanding any copyright notation herein.

\bibliographystyle{ACM-Reference-Format}
\bibliography{biblio,oran-biblio}

\clearpage
\appendix

\section{RAN Implementation, Setup, and Training}
\label{app-sec:ran-impl}
\simpletitle{Deployment in O-RAN} \frameworkx's offline procedure runs as an rApp in the \nonrt \ac{ric}, which accesses \ac{ran} telemetry over the O1 interface, while its online procedure runs inside the \drl xApp in the \nearrt \ac{ric}. The rApp conveys the \ac{gmrf} of each regime to the xApp through the A1 interface, extending its policy component to carry the precision matrices.

\subsection{Platform and Traffic}
\label{app-sec:ran-platform}
The \ac{bs} connects through the E2 termination to an \ac{osc} near-real-time \ac{ric} deployed on Colosseum. Every second, it reports to the xApp the per-slice \acp{kpi} that define the environment of the agents (\eg throughput, buffer occupancy, requested resources), and the xApp returns slicing and scheduling actions through \ac{ric} Control Messages. \acp{ue} belong to two slices, \ac{embb} and \ac{urllc}, and join and leave the \ac{bs} coverage dynamically. We use \ac{mgen}~\cite{mgen} to reproduce the traffic of the Madrid \ac{bs} on which \ac{ticc} identifies $\{c_1,c_2,c_3\}$ (\ref{d3}), so that the traffic statistics over $1$-minute windows match those of the production \ac{bs}. As the dataset carries no slice notion, we split the measured load into two slices~\cite{commag-aioran-wines}: \ac{urllc} \acp{ue} receive $10$\:kbps in all regimes, while \ac{embb} traffic reaches up to $12.85$\:Mbps in $c_1$, $615.7$\:kbps in $c_2$, and $7.74$\:Mbps in $c_3$. Only this partition is synthesized, and the negligible \ac{urllc} share cannot reshape the regimes.

\subsection{Experimental Configurations}
\label{app-sec:exp-config}
The experiments of \S\ref{subsubsec:results-ran} are listed in Table~\ref{tab:exp-settings}. Each experiment lasts $30$ minutes and follows one of five traffic profiles, which differ in the sequence and duration of the regimes. Each element reads as follows: $e_{\textrm{GP}-1-6}$ is an experiment with the \ac{gp} agent, traffic profile~1, and $6$ \acp{ue} ($3$ on the \ac{embb} slice and $3$ on the \ac{urllc} slice). In GP-CL, continual learning is active for $8$ minutes during $c_2$ and $c_3$ at the beginning of the profile. \ac{gp}-L runs on profiles~1--3.

\begin{table*}[tb]
\centering
\caption{Configurations of the \ac{ran} experiments on Colosseum}%
\label{tab:exp-settings}%
\vspace*{-2ex}
\resizebox{\textwidth}{!}{%
	\begin{tabular}{rcccccccccc}
		\toprule
		\multirow{4}{*}{\textsc{Agent}} & \multicolumn{2}{c}{\textsc{Exp. Prof.~1}} & \multicolumn{2}{c}{\textsc{Exp. Prof.~2}} & \multicolumn{2}{c}{\textsc{Exp. Prof.~3}} & \multicolumn{2}{c}{\textsc{Exp. Prof.~4}} & \multicolumn{2}{c}{\textsc{Exp. Prof.~5}} \\
		& \multicolumn{2}{c}{$c_1,c_2,c_3$} & \multicolumn{2}{c}{$c_1,c_2,c_1$} & \multicolumn{2}{c}{$c_2,c_3,c_2$} & \multicolumn{2}{c}{$c_1,c_2,c_1$} & \multicolumn{2}{c}{$c_2,c_3,c_2$} \\
		& \multicolumn{2}{c}{$10,10,10$ (min.)} & \multicolumn{2}{c}{$10,10,10$ (min.)} & \multicolumn{2}{c}{$10,10,10$ (min.)} & \multicolumn{2}{c}{$15,5,10$ (min.)} & \multicolumn{2}{c}{$15,5,10$ (min.)} \\
		\cmidrule{2-3}\cmidrule{4-5}\cmidrule{6-7}\cmidrule{8-9}\cmidrule{10-11}
		& 6 & 4 & 6 & 4 & 6 & 4 & 6 & 4 & 6 & 4 \\
		\midrule
		GP & $e_{\textrm{GP}-1-6}$ & $e_{\textrm{GP}-1-4}$ & $e_{\textrm{GP}-2-6}$ & $e_{\textrm{GP}-2-4}$ & $e_{\textrm{GP}-3-6}$ & $e_{\textrm{GP}-3-4}$ & $e_{\textrm{GP}-4-6}$ & $e_{\textrm{GP}-4-4}$ & $e_{\textrm{GP}-5-6}$ & $e_{\textrm{GP}-5-4}$ \\
		GP-L & $e_{\textrm{GP-L}-1-6}$ & $e_{\textrm{GP-L}-1-4}$ & $e_{\textrm{GP-L}-2-6}$ & $e_{\textrm{GP-L}-2-4}$ & $e_{\textrm{GP-L}-3-6}$ & $e_{\textrm{GP-L}-3-4}$ & - & - & - & - \\
		GP-CL & $e_{\textrm{GP-CL}-1-6}$ & $e_{\textrm{GP-CL}-1-4}$ & $e_{\textrm{GP-CL}-2-6}$ & $e_{\textrm{GP-CL}-2-4}$ & $e_{\textrm{GP-CL}-3-6}$ & $e_{\textrm{GP-CL}-3-4}$ & - & - & - & - \\
		A1 & $e_{\textrm{A}1-1-6}$ & $e_{\textrm{A}1-1-4}$ & $e_{\textrm{A}1-2-6}$ & $e_{\textrm{A}1-2-4}$ & $e_{\textrm{A}1-3-6}$ & $e_{\textrm{A}1-3-4}$ & $e_{\textrm{A}1-4-6}$ & $e_{\textrm{A}1-4-4}$ & $e_{\textrm{A}1-5-6}$ & $e_{\textrm{A}1-5-4}$ \\
		A2 & $e_{\textrm{A}2-1-6}$ & $e_{\textrm{A}2-1-4}$ & $e_{\textrm{A}2-2-6}$ & $e_{\textrm{A}2-2-4}$ & $e_{\textrm{A}2-3-6}$ & $e_{\textrm{A}2-3-4}$ & $e_{\textrm{A}2-4-6}$ & $e_{\textrm{A}2-4-4}$ & $e_{\textrm{A}2-5-6}$ & $e_{\textrm{A}2-5-4}$ \\
		A3 & $e_{\textrm{A}3-1-6}$ & $e_{\textrm{A}3-1-4}$ & $e_{\textrm{A}3-2-6}$ & $e_{\textrm{A}3-2-4}$ & $e_{\textrm{A}3-3-6}$ & $e_{\textrm{A}3-3-4}$ & $e_{\textrm{A}3-4-6}$ & $e_{\textrm{A}3-4-4}$ & $e_{\textrm{A}3-5-6}$ & $e_{\textrm{A}3-5-4}$ \\
		A123 & $e_{\textrm{A}123-1-6}$ & $e_{\textrm{A}123-1-4}$ & $e_{\textrm{A}123-2-6}$ & $e_{\textrm{A}123-2-4}$ & $e_{\textrm{A}123-3-6}$ & $e_{\textrm{A}123-3-4}$ & $e_{\textrm{A}123-4-6}$ & $e_{\textrm{A}123-4-4}$ & $e_{\textrm{A}123-5-6}$ & $e_{\textrm{A}123-5-4}$ \\
		\bottomrule
	\end{tabular}
}
\vspace*{-2ex}
\end{table*}

\subsection{Training Specialized and \ac{gp} Agents}
\label{app-sec:training-gp-spec-agents}
\begin{figure*}[tb]
\centering%
\subfloat[Agents \ac{gp} and \ac{gp}-L~\label{fig:training-gp}]{%
	\includegraphics[width=.245\textwidth,keepaspectratio]{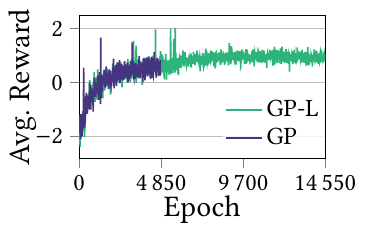}}%
~%
\subfloat[Agent trained on~$c_1$~\label{fig:training-c1}]{%
	\includegraphics[width=.245\textwidth,keepaspectratio]{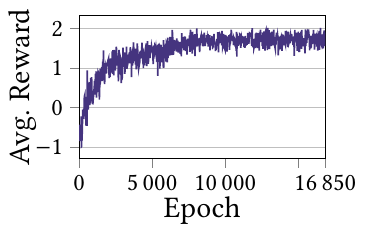}}%
~%
\subfloat[Agent trained on~$c_2$~\label{fig:training-c2}]{%
	\includegraphics[width=.245\textwidth,keepaspectratio]{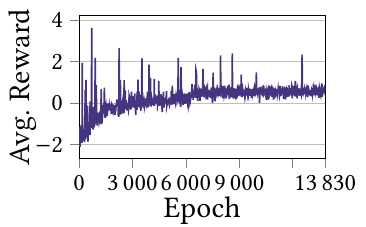}}%
~%
\subfloat[Agent trained on~$c_3$~\label{fig:training-c3}]{%
	\includegraphics[width=.245\textwidth,keepaspectratio]{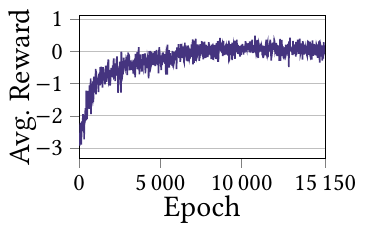}}%
\vspace*{-2.5ex}%
\Description{Training agents: convergence of the average reward}%
\caption{Training agents: convergence of the mean training reward}%
\label{fig:agents-training}%
\vspace*{-2ex}%
\end{figure*}

The xApp embeds a \drl agent that observes, through an autoencoder, an $M\times K\times L$ input with $M\!=\!10$ measurements of $K\!=\!3$ \acp{kpi} (\txbrate, \txpkts, \dlbuff) for each of the $L$ slices. The \ac{gp} agents were trained on a public dataset and provided by the authors of~\cite{tmc-coloran-wines}. Both domains train clipped-\ac{ppo} agents with the hyperparameters of Table~\ref{tab:drl-hyperparams}, identical for the \ac{gp} and the specialized agents within each domain, and Figure~\ref{fig:agents-training} shows the convergence of their mean training reward.

\begin{table}[tb]
\centering
\footnotesize
\setlength{\tabcolsep}{2.4pt}
\caption{\ac{drl} agent hyperparameters. Both domains use clipped \ac{ppo} with $\gamma\!=\!0.99$ and $\epsilon\!=\!0.2$; within a domain, the \ac{gp} and specialized agents share the same settings.}
\label{tab:drl-hyperparams}
\vspace*{-2ex}
\begin{tabular}{@{}lll@{}}
	\toprule
	& \ac{abr} (Pensieve, PyTorch) & \ac{ran} (xApp, TF-Agents) \\
	\midrule
	Algorithm           & PPO (clipped)                 & PPO (clipped, \ac{gae}) \\
	State / input       & $6\times8$                    & $10\times3\times L$ (slices $L$) \\
	Action space        & $6$ bitrate levels            & per-slice scheduling \\
	Hidden units / learning rate & $128$ / $10^{-4}$ (Adam) & $(30,30,30)$ actor \& value / $10^{-3}$ \\
	PPO epochs per update / batch & $5$ / $100$       & $10$ / $64$ \\
	Reward              & \ac{qoe} (bitrate, rebuf, smooth.) & weighted \ac{kpi} sum \\
	Training epochs     & \ac{gp} $100$k (Lumos5G), $48$k (Irish) & \ac{gp} $4.8$k, \ac{gp}-L $14.6$k, specialists $13.8$--$16.9$k \\
	\bottomrule
\end{tabular}
\vspace*{-2ex}
\end{table}

\simpletitle{Longer training of the \ac{gp} agent} \ac{gp}-L uses the same pipeline, data, and hyperparameters as \ac{gp}, and one training step processes the same number of samples for all agents; we drop the steps logged twice around its four checkpoint restarts. Its mean training reward matches that of \ac{gp} up to $4{,}820$ epochs ($0.58$) and keeps rising afterwards ($0.75$ over $4{,}820$--$7{,}000$ epochs, $0.92$ over $7{,}000$--$10{,}000$, and $0.94$--$0.96$ until the end), with a flat trend over the last third of training. In contrast, its episode training reward and evaluation reward stay within the $95\%$ bootstrap interval of the final value of \ac{gp} in every window of $2{,}000$--$3{,}000$ epochs. In steps, \ac{gp}-L matches one specialist ($95\%$ of the mean specialist) but not the three together ($32\%$); since its mean training reward has plateaued, we do not expect a longer run to change it.

\section{Sensitivity to $\alpha$, $N_{\min}$, and the TICC Parameters}
\label{app:sensitivity}
\label{app-sec:ticc}
\simpletitle{Sensitivity to $\alpha$} Raising $\alpha$ (\eg $0.01\!\to\!0.20$) increases both the false-novelty rate and the flag power; we use $\alpha\!=\!0.05$. At this level, a hard commitment on the $22\%$ of ambiguous windows can run the wrong specialist (up to $24\%$ \ac{qoe} loss), whereas routing them to the nearest regime keeps the loss within $4\%$.

\simpletitle{Sensitivity to $N_{\min}$} We scale $N_{\min}$ from $0.25\times$ to $3\times$ its default (the occupancy of the rarest surviving regime). Removed regimes that the survivors already cover (Transitional, Poor) trigger nothing. The distinct Good regime is committed correctly at the default ($3$ commits, all on the dropped signature), while halving $N_{\min}$ detects it sooner but adds $1$ to $2$ spurious commits, and doubling it remains correct but more conservative.

\simpletitle{TICC parameters} The window size $w$ and the smoothness $\beta$ interact: on \ref{d4}, $w\!=\!3$ needs $\beta\!=\!200$, whereas $w\!=\!15$ needs $\beta\!\geq\!600$.

\section{Additional ABR Results}
\label{app:abr-extra}
\simpletitle{Irish 5G setup} We use the download traces of the Irish 5G dataset~\cite{raca2020beyond} and the Pensieve simulator with a $5/10/20/40/80/160$\,Mbps ladder. Traces are cut into $240$\,s pieces (chronological $80/20$ split); spliced sessions play $120$\,s of a static trace followed by a driving trace. \ac{ticc} runs on the rollouts of a \ac{gp} policy on the static training traces, with $|\mathcal{C}|$ selected by \ac{bic} with an overlap-corrected effective sample size and by held-out log-likelihood; the specialists are trained in parallel with a simplified Distral~\cite{teh2017distral}: each adds to its \ac{ppo} loss a \ac{kl} penalty toward a shared policy distilled from both ($2\times24$k epochs, the \ac{gp} budget); in the hidden-regime setting, they use \ac{ppo} alone. In the hidden-regime setting of claim~B, the state rows that carry throughput and download-time history are set to zero for every policy, while \frameworkx's selection still observes them.

\begin{table}[tb]
\centering
\caption{Single policies trained with better trace sampling (\ac{qoe} per video, $3$ seeds; Irish in the hidden-regime setting). Balanced: equal sampling probability per \frameworkx regime.}
\label{tab:plume}
\vspace*{-2ex}
\footnotesize
\setlength{\tabcolsep}{4pt}
\begin{tabular}{@{}lrrrrrr@{}}
	\toprule
	\textbf{Set} & \textbf{\ac{gp}} & \textbf{\ac{gp} retrained} & \textbf{Plume-Static} & \textbf{Plume-Dynamic} & \textbf{Balanced} & \textbf{\frameworkx} \\
	\midrule
	Irish static   & $9{,}965$  & -- & $9{,}727$  & $9{,}064$  & $10{,}204$ & $10{,}546$ \\
	Irish spliced  & $3{,}427$  & -- & $2{,}789$  & $3{,}809$  & $4{,}279$  & $6{,}167$ \\
	Irish driving  & $-2{,}722$ & -- & $-6{,}817$ & $-7{,}848$ & $-3{,}381$ & $-1{,}761$ \\
	Lumos5G        & $11{,}217$ & $12{,}177$ & $11{,}795$ & $12{,}098$ & $11{,}846$ & $11{,}978$ \\
	\bottomrule
\end{tabular}
\vspace*{-2ex}
\end{table}

\simpletitle{Better-trained single policies} Table~\ref{tab:plume} compares \frameworkx with single policies trained with the two samplers of Plume~\cite{patel2024gelato} and with equal sampling per \frameworkx regime, all with the trainer, traces, and epochs of each dataset's \ac{gp}: on Irish, \frameworkx is above both Plume variants on all three sets (Holm $p\!<\!0.01$, except Plume-Dynamic on static traces, $p\!=\!0.25$). On Lumos5G, the \ac{gp} retrained with the pipeline of these baselines is $1.6\%$ above \frameworkx and no arm differs significantly from \frameworkx, so the gain over the original \ac{gp} comes mostly from training, as claim~A predicts.

\simpletitle{Replication on Lumos5G with an $8$--$750$\,Mbps ladder} (set before training, as $20$--$160$\,Mbps makes the top rung near-optimal on 5G). Here the \ac{ticc} regimes depend on the policy that generates the telemetry, so we split the specialists by radio technology (4G/5G), as declared before training. Claim~D holds: driving windows are flagged more often than walking ones in $3/3$ seeds, with at most $3.3\%$ false flags before a spliced change. Claim~B holds with oracle selection ($+3.6\%$, $3/3$ seeds), not online ($-2.1\%$): a 4G session routed to the 5G specialist stalls. With the \ac{ticc} regimes, \frameworkx's per-chunk selection does not reproduce the regimes (accuracy $43\%$) and Oboe's selection with the same specialists is $27\%$ better on driving traces; with the 4G/5G specialists, accuracy is $89$--$90\%$ and the two are within $\pm2\%$.

\section{Oboe Reimplementation}
\label{app:oboe}
The public Oboe repository contains traces but not the system, so we reimplement it from the paper~\cite{akhtar2018oboe}: a network condition is the mean and coefficient of variation of throughput, changes are detected with Bayesian online change-point detection~\cite{adams2007bocpd}, and a ConfigMap, built on synthetic traces as in Oboe (in a variant, on segments of the training traces), stores the best configuration per condition. We adapt three elements: \textit{(i)}~we replace the linear $0.05$--$10$\,Mbps grid, which does not fit 5G, with a log-spaced grid of means from $0.2$\,Mbps to $3\times$ the top rung; \textit{(ii)}~we use one throughput sample per chunk and refine the condition over the first $5$ chunks of a segment; and \textit{(iii)}~we tune the hazard rate and input scaling of the detector on the training traces. With the same \ac{drl} specialists, Oboe-Select maps each condition to the specialist with the best training \ac{qoe}; with the same experts, MPC+Oboe and MaaT-MPC choose a RobustMPC discount~\cite{yin2015control} from the ConfigMap and per regime, respectively. Table~\ref{tab:oboe} reports the same-expert comparison.

\begin{table}[tb]
\centering
\caption{Same experts (RobustMPC discounts): MaaT-MPC against MPC+Oboe. Unit = trace; \ac{qoe} difference with $95\%$ bootstrap interval, Holm-adjusted Wilcoxon $p$, and switches per minute.}
\label{tab:oboe}
\vspace*{-2ex}
\footnotesize
\setlength{\tabcolsep}{4pt}
\begin{tabular}{@{}lrrrr@{}}
	\toprule
	\textbf{Set} & \textbf{Traces} & \textbf{\ac{qoe} difference} & \textbf{Holm $p$} & \textbf{Switches/min} \\
	\midrule
	Lumos5G                          & $20$ & $+1.1\%$ $[-0.5, +3.3]$   & $0.88$ & $0.9$ / $5.3$ \\
	Irish static                     & $14$ & $+4.4\%$ $[+0.6, +13.0]$  & $0.18$ & $0.7$ / $3.7$ \\
	Irish spliced                    & $24$ & $+12.8\%$ $[+1.8, +50.1]$ & $0.05$ & $0.9$ / $4.0$ \\
	Irish driving                    & $18$ & $-4.3\%$ $[-92.0, +8.1]$  & $0.88$ & $0.7$ / $3.4$ \\
	Lumos5G $8$--$750$, walking      & $20$ & $-1.0\%$ $[-2.2, +0.8]$   & $0.88$ & $1.9$ / $4.6$ \\
	Lumos5G $8$--$750$, spliced      & $20$ & $+3.0\%$ $[-1.3, +9.3]$   & $0.88$ & $2.4$ / $5.5$ \\
	Lumos5G $8$--$750$, driving      & $20$ & $+2.2\%$ $[-2.4, +6.7]$   & $0.88$ & $2.3$ / $6.1$ \\
	\midrule
	Pooled (Stouffer)                & & $z\!=\!+2.24$, $p\!=\!0.025$ & & \\
	\bottomrule
\end{tabular}
\vspace*{-2ex}
\end{table}

\section{Router Comparison}
\label{app:routers}
All routers see the same window (the last $8$ chunks) and choose among the same specialists; regimes without a specialist serve as unseen regimes. We implement each router as in its paper~\cite{hendrycks2017baseline,lee2018simple,sadinle2019least}, and set every router that can abstain to the same $5\%$ false-novelty rate. The safety nets of Rotman et al.~\cite{rotman2020online} enter only the \ac{qoe} comparison. Table~\ref{tab:routers} reports detection. In \ac{qoe}, the conformal layer does not change which specialist acts, so \frameworkx equals the argmax router. On the Lumos5G replication, other routers obtain up to $+43\%$ with one specialist removed, because the broad Gaussian of the 5G regime absorbs other windows and the nearest-specialist rule picks a poor substitute; choosing the best substitute on these traces would use the unseen regime's data.

\begin{table}[tb]
\centering
\caption{Detection of unseen regimes: \ac{auroc} with all specialists / mean over one regime removed; accuracy on known regimes in parentheses.}
\label{tab:routers}
\vspace*{-2ex}
\footnotesize
\setlength{\tabcolsep}{4pt}
\begin{tabular}{@{}llll@{}}
	\toprule
	\textbf{Router} & \textbf{Lumos5G} & \textbf{Irish} & \textbf{Lumos5G $8$--$750$} \\
	\midrule
	\frameworkx (Mahalanobis, conformal)  & $0.33$ / $0.60$ ($0.80$) & $0.99$ / $0.87$ ($0.91$) & $0.96$ / $0.89$ ($0.90$) \\
	Euclidean distance, conformal         & $0.30$ / $0.51$ ($0.82$) & $0.96$ / $0.84$ ($0.89$) & $0.93$ / $0.88$ ($0.84$) \\
	Max softmax~\cite{hendrycks2017baseline} & $0.64$ / $0.49$ ($0.91$) & $0.30$ / $0.50$ ($0.90$) & $0.36$ / $0.58$ ($0.91$) \\
	Abnormality module~\cite{hendrycks2017baseline} & $0.67$ / $0.86$ ($0.91$) & $0.96$ / $0.50$ ($0.90$) & $0.93$ / $0.80$ ($0.90$) \\
	Mahalanobis, deep features~\cite{lee2018simple} & $0.69$ / $0.94$ ($0.91$) & $0.58$ / $0.73$ ($0.91$) & $0.71$ / $0.75$ ($0.88$) \\
	Class-specific conformal~\cite{sadinle2019least} & $0.69$ / $0.49$ ($0.94$) & $0.36$ / $0.50$ ($0.93$) & $0.38$ / $0.59$ ($0.93$) \\
	\bottomrule
\end{tabular}
\vspace*{-2ex}
\end{table}

\section{Simpler Regime Discovery}
\label{app:regime-ablation}
We replace \ac{ticc} with k-means, \ac{dtw} k-means, a per-chunk Gaussian hidden Markov model (as in CS2P~\cite{sun2016cs2p}), a threshold rule on throughput, and random groups of training traces, with the same number of regimes (Table~\ref{tab:regime-ablation}). On Irish, \ac{ticc} is the only method significantly above the \ac{gp}, but no simpler method is significantly below \ac{ticc}. On Lumos5G, retrained in the same way, the simpler groupings beat the original \ac{gp} by $7$--$10\%$ and \ac{ticc} by $1.9\%$ (\frameworkx: $+6.3\%$), so the gain comes from retraining.

\begin{table}[tb]
\centering
\caption{Simpler regime discovery. \ac{abr}: \ac{qoe} difference against the \ac{gp} ($^{*}$: Holm-adjusted $p\!<\!0.05$). \ac{ran}: median regime dwell time on the three Madrid cells.}
\label{tab:regime-ablation}
\vspace*{-2ex}
\footnotesize
\setlength{\tabcolsep}{4pt}
\begin{tabular}{@{}lrrr@{}}
	\toprule
	\textbf{Method} & \textbf{Irish (hidden regime)} & \textbf{Lumos5G} & \textbf{\ac{ran} dwell [s]} \\
	\midrule
	\ac{ticc} (retrained) & $+7.1\%^{*}$ & $+1.9\%$ & $160$--$524$ \\
	\ac{dtw} k-means   & $+6.8\%$     & $+8.7\%^{*}$ & $3$--$6$ \\
	k-means            & $+5.7\%$     & $+9.0\%$ & $8$--$11$ \\
	Hidden Markov model & $+3.2\%$    & $+8.9\%$ & $1$--$12$ \\
	Threshold rule     & $+1.7\%$ to $+3.8\%$ & $+10.0\%^{*}$ & $7$--$9$ \\
	Random groups      & $+2.9\%$     & $+6.9\%^{*}$ & $1$ \\
	\bottomrule
\end{tabular}
\vspace*{-2ex}
\end{table}

\section{Adding a Specialist for a New Profile}
\label{app:lifecycle}
On Irish traces, we train a third specialist on the $72$ driving training pieces of \ac{gp}-CL and add it without changing the two static ones (one seed). Static and spliced \ac{qoe} is unchanged ($p\!=\!0.78$, $0.51$), though $6\%$ of static chunks (the false-novelty rate) reach it; driving \ac{qoe} rises by $1.4$ per video ($p\!=\!0.06$), below \ac{gp}-CL and a policy retrained on all traces. Trained only on flagged stretches, it lowers static \ac{qoe} ($p\!=\!0.07$) unless a $3$-window persistence gate filters false flags.

\end{document}